\documentclass[a4paper,fleqn]{cas-dc}
\let\printorcid\relax

\usepackage[numbers, sort&compress]{natbib}

\def\tsc#1{\csdef{#1}{\textsc{\lowercase{#1}}\xspace}}
\tsc{WGM}
\tsc{QE}

\usepackage[rightcaption]{sidecap}
\usepackage{tikz,float}		  
\usetikzlibrary{positioning}
\usepackage{booktabs,multirow,tabularx,array}  
\usepackage{algorithm}
\usepackage[noend]{algpseudocode}
\usepackage[percent]{overpic}
\tikzset{
  arr/.style={-Stealth,thick},
  inpt/.style={circle,draw,inner sep=1pt,minimum size=6mm},
  block/.style={
    rectangle,draw,fill=white,
    align=center,inner sep=4pt
  }
}
\usetikzlibrary{shadows,shadows.blur,positioning,arrows.meta,spy}
\usetikzlibrary{positioning,fit,backgrounds,arrows.meta}

\usepackage{pgfplots}
\pgfplotsset{compat=1.15}
\usepackage{mathrsfs}
\usetikzlibrary{arrows}
\usepackage{comment}
\usepackage{physics}
\usepackage{pgfplots}
\pgfplotsset{width=7cm,compat=1.15}
\usepgfplotslibrary{patchplots}
\usepackage{filecontents}
\usepackage{pgfplotstable}
\usepackage{circuitikz}
\usepackage{graphicx} 
\usepackage{subcaption}
\usepackage{hyperref}
\usetikzlibrary{positioning, calc}
\usetikzlibrary{positioning, shapes.geometric}
\usetikzlibrary{calc}
\begin{document}
\let\WriteBookmarks\relax
\def\floatpagepagefraction{1}
\def\textpagefraction{.001}

\shorttitle{}    

\shortauthors{}  

\title [mode = title]{Parallelizing Nonlinear Photonic Neural Networks}  



%

\author{Jack Morrison}
\cormark[1]
\cortext[1]{Corresponding author}
\ead{jmorris6@stevens.edu}
\credit{Methodology, Software, Investigation, Writing - Original Draft}

\author{Daniel López}
\credit{Conceptualization, Investigation, Writing - Review \& Editing}
\author{Nirmal Dangi}
\credit{Investigation}
\author{Usman Khan}
\credit{Investigation}
\author{Santosh Kumar}
\credit{Project administration, Writing - Review \& Editing}
\author{Yuping Huang}
\credit{Supervision, Writing - Review \& Editing}





\affiliation{organization={Center for Quantum Science and Engineering, Department of Physics, Stevens Institute of Technology},
            city={Hoboken},
            postcode={07030}, 
            state={New Jersey},
            country={USA}}









\begin{abstract}
Parallel data processing is key to the acceleration of many machine learning models. Here, we demonstrate a parallelized nonlinear photonic neural network (NPNN) that exploits co-propagating, non-interacting optical modes to enable the simultaneous execution of multiple machine-learning tasks. By leveraging nonlinear optical processing of frequency comb lines, we perform multiple forward passes concurrently across two and four isolated frequency bands. This parallel operation effectively increases processing throughput during both training and inference. The system achieves low optical loss and high classification accuracy across all operating bands for the make-moons binary classification task. We further demonstrate the simultaneous execution of two distinct classification tasks, highlighting  the ability of the architecture to support heterogeneous machine-learning operations. To further improve the reliability of the NPNN, we introduce and experimentally demonstrate a comb-line phase-flattening technique that compensates for frequency-dependent phase variations and enables more uniform nonlinear interactions across the operating channels. The combination of frequency-domain parallelism, nonlinear optical processing, and phase stabilization provides an efficient and scalable framework for photonic machine learning. Our results establish a pathway toward high-throughput, low-latency, and scalable on-chip photonic processors capable of executing multiple machine-learning workloads simultaneously.
\end{abstract}




\begin{keywords}
 \sep Optical neural networks \sep Nonlinear Optics \sep Machine learning
\end{keywords}

\maketitle

\section{Introduction}

Artificial intelligence (AI) and machine learning (ML) are driving an unprecedented demand for computational throughput. Modern models require increasingly large numbers of operations and substantial data movement between memory and processing units. Although electronic accelerators have enabled remarkable advances in ML, further scaling is increasingly constrained by energy consumption, memory bandwidth, and data-movement overheads \cite{horowitz2014}. These challenges have motivated the development of alternative computing architectures that can exploit physical degrees of freedom beyond those available in conventional electronic processors.

Photonic systems offers an attractive approach to addressing these challenges. Optical fields provide high bandwidth and low propagation latency. They can also process multiple channels simultaneously through wavelength, spatial, temporal, and modal multiplexing \cite{hughes2018, Tait2017, shen2017deep, Li2022, Fu2024}. These properties have motivated extensive research into photonic and optical neural networks (PNNs) for accelerating machine-learning workloads. Demonstrated applications include matrix multiplication, convolution, nonlinear activation, and other neural-network operations \cite{lin2018, Bu:22, kumar2023observation, aifer2025solvingcomputecrisisphysicsbased, li2023photonicsneuromorphic}. Recent studies have also identified parallelism and spectral multiplexing as important routes toward increasing the computational density and scalability of photonic processors \cite{Farmakidis2024, Zhang2026}.

Despite these advantages, scaling photonic neural networks remains a significant challenge. Computational capacity can be increased through spatial, temporal, or spectral scaling. However, each approach introduces practical trade-offs in optical loss, signal-to-noise ratio, device complexity, and nonlinear processing fidelity \cite{Zhang2026}. Spectral parallelism is particularly attractive because multiple frequency channels can propagate simultaneously through the same optical components. This enables multiple computational streams to share the same physical hardware. Most demonstrations of frequency-multiplexed photonic neural networks, however, have focused on increasing the number of operations within a single computational workload. An important complementary opportunity is to use these parallel optical channels to execute multiple neural-network forward passes simultaneously.

Our previous work established a hybrid photonic--digital neural-network architecture based on nonlinear optical processing of frequency-comb lines \cite{Lopez:26}. The architecture uses second-harmonic (SHG) and sum-frequency generation (SFG) to implement a nonlinear self-convolution operation. The nonlinear optical process performs the computationally intensive transformation. The remaining operations are implemented digitally. Using physics-aware training (PAT) \cite{Wright2022}, the phases of the frequency-comb lines can be used as trainable parameters. This enables the nonlinear optical layer to be incorporated into the optimization of the complete neural network. The approach provides a programmable nonlinear photonic neural-network (NPNN) layer while retaining the flexibility of hybrid digital--optical processing.

Here, we extend this architecture from a single computational stream to a frequency-parallel architecture in which multiple neural-network forward passes are executed concurrently. We exploit co-propagating, non-interacting frequency bands to encode independent computational streams within the same optical system. We experimentally demonstrate parallel operation using two and four frequency bands and show that independent models can be trained and evaluated simultaneously with high classification accuracy and minimal cross-interference. We further demonstrate that different frequency channels can perform distinct classification tasks, extending frequency-domain parallelism to heterogeneous machine-learning operations. Finally, we introduce a comb-line phase-flattening technique that compensates for frequency-dependent phase variations and improves the uniformity of the nonlinear optical processing across the frequency channels. By scaling computation in frequency space rather than by adding physical hardware or increasing processing time, this work establishes frequency-domain parallelization as a promising route toward high-throughput, scalable nonlinear photonic neural networks.

\section{Model}

To model the NPNN, we first define the frequency-domain dynamics of the nonlinear optical system. The upconversion process consists of second-harmonic and sum-frequency generation, where two incident light frequencies $\omega_1$ and $\omega_2$ add together to generate a new frequency: $\omega_{out}=\omega_1+\omega_2$. When applied to a set of $N$ comb lines, the result is $2N-1$ peaks in the upconverted spectrum, in a phase-dependent nonlinear self-convolution. All comb lines interact with all other comb lines in the upconversion. However, if separate bands of comb lines are selected with enough spacing between them, the upconverted spectrum will resolve into distinct regions of useful intraband interaction and interband interaction to be ignored. If these intrabands behave similarly enough under upconversion, we can employ multiple bands interchangeably in the forward pass of a machine learning model.
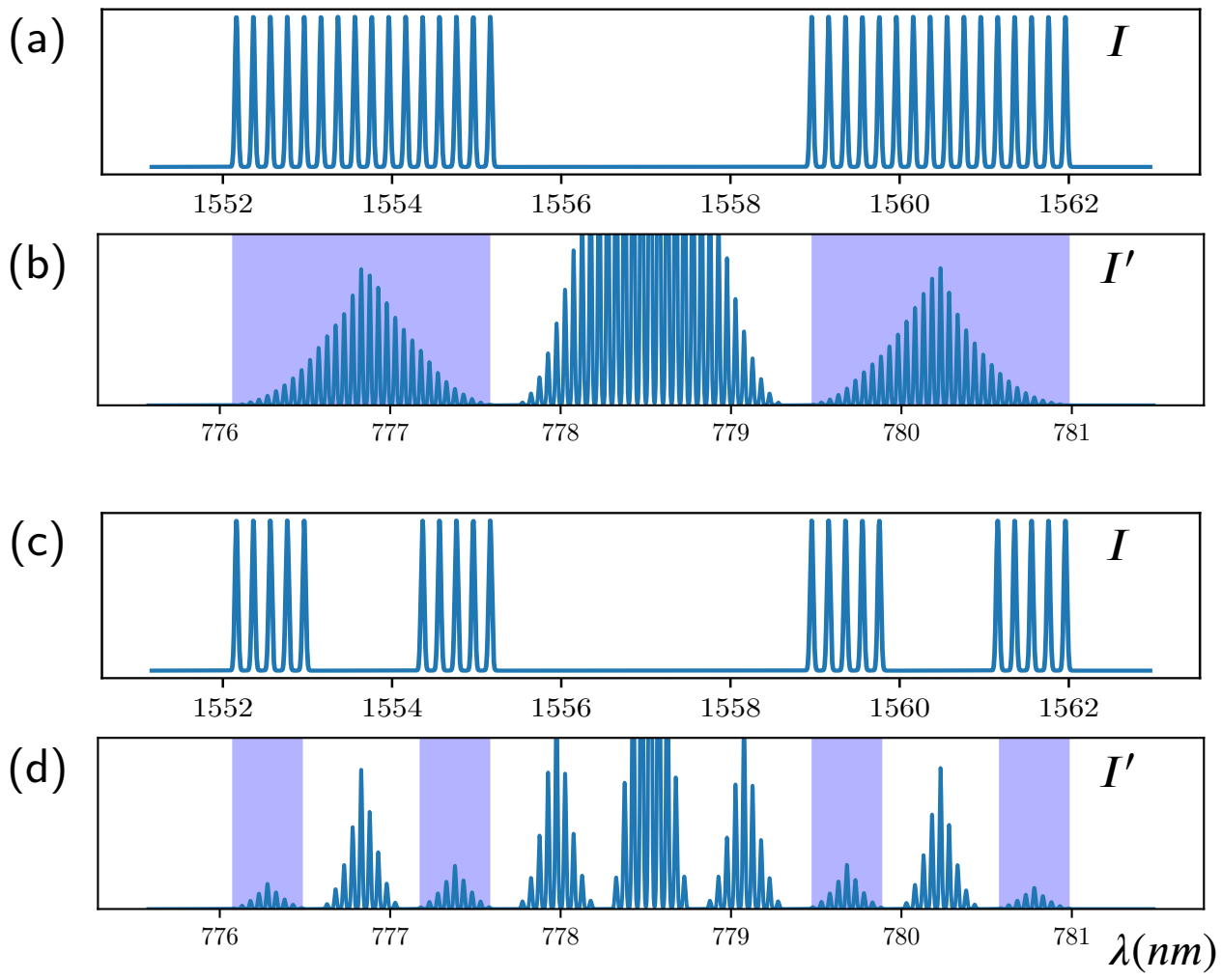
\begin{figure}[pos=h]
	\centering
    \begin{tikzpicture}
        \node[] at (0,0) (a) {\includegraphics[width=0.45\textwidth, height=0.07\textheight]{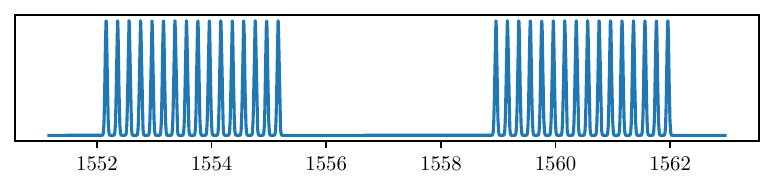}};
        \node[] at ([yshift=-1.55cm]a) (b) {\includegraphics[width=0.45\textwidth, height=0.07\textheight]{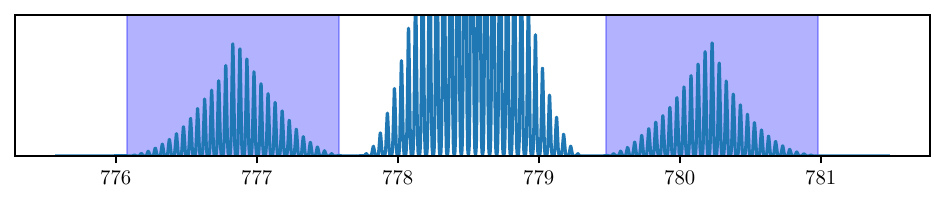}};
        \node[] at ([yshift=-1.9cm]b) (c){\includegraphics[width=0.45\textwidth, height=0.07\textheight]{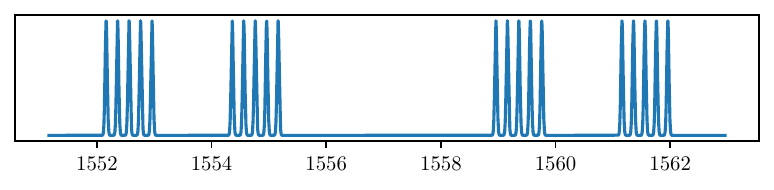}};
        \node[] at ([yshift=-1.55cm]c) (d) {\includegraphics[width=0.45\textwidth, height=0.07\textheight]{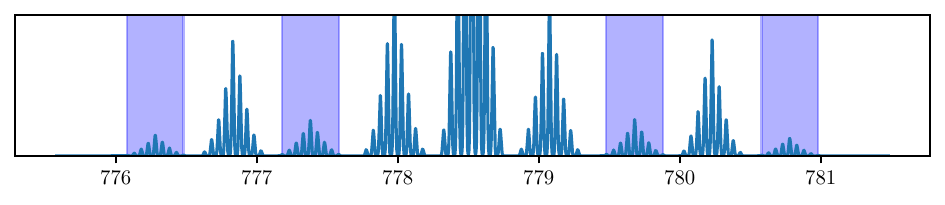}};      
        \node[] at ([xshift=-4.2cm,yshift=0.5cm]a){(a)};
        \node[] at ([xshift=3.2cm,yshift=0.5cm]a){$I$};
        \node[] at ([xshift=-4.2cm,yshift=0.5cm]b){(b)};
        \node[] at ([xshift=3.2cm,yshift=0.5cm]b){$I'$};
        \node[] at ([xshift=-4.2cm,yshift=0.5cm]c){(c)};
        \node[] at ([xshift=3.2cm,yshift=0.5cm]c){$I$};
        \node[] at ([xshift=-4.2cm,yshift=0.5cm]d){(d)};
        \node[] at ([xshift=3.2cm,yshift=0.5cm]d){$I'$};
        \node[] at ([xshift=3.5cm,yshift=-0.75cm]d){$\lambda (nm)$};
    \end{tikzpicture}
	\caption{Simulated bands of incident comb lines, and resultant upconverted spectrum for the (a,b): two-band schema and (c,d): four-band schema. Useful intraband regions for each case are highlighted in blue.}
    \vspace{1mm}
    \label{fig:combbands}
\end{figure}

For example, if we have two operating bands, a lower frequency band $A=[\omega^A_{min}, \omega^A_{max}]$ and higher frequency band $B=[\omega^B_{min}, \omega^B_{max}]$, then for the interband region to not overlap we require
\begin{align*}
\omega^A_{min}+\omega^B_{min}>2\omega^A_{max}\\
\omega^A_{max}+\omega^B_{max}<2\omega^B_{min}
\end{align*}
In the upconverted domain, the bottom of the interband must be above the top of the lower intraband, and the top of the interband must be below the bottom of the upper intraband. This rearranges to
\begin{align*}
\omega^A_{max}-\omega^A_{min}<\omega^B_{min}-\omega^A_{max}\\
 \omega^B_{max}-\omega^B_{min}<\omega^B_{min}-\omega^A_{max}
\end{align*}
So long as the band gap is wider than both combline bands, the useful upconverted regions will be distinct. For bands of equal size, we allocate one third of the comb lines to each band as illustrated in Fig.~\ref{fig:combbands}(a,b). The outer regions highlighted in blue are the intraband upconversion regions, which behave identically to how they would if the bands were passed individually. The center region arises from SFG between the bands, and is neglected.
To achieve four distinct bands, we subdivide them again as shown in Figure \ref{fig:combbands}(c,d), where four narrower comb line bands generate four intrabands in the upconversion. This fractalization can in theory be repeated indefinitely, though in practice is quickly limited by the number of available comb lines and the diminishing sizes of the bands. For our range of 50 comb lines, we employ two bands of 16, and then four bands of 5 comb lines.

First, we derive an analytical model of the discrete comb line upconversion. We neglect constant leading coefficients, as later we perform normalization measurements to numerically account for proportionality constants and experimental loss factors. Under the undepleted pump approximation and assuming a polarized input field, the complex amplitude of each upconverted frequency component of the output field is governed by \cite{boyd2020}
\begin{align}
A'_q \propto
\sum_{m, n} A_m A_n \, \text{sinc}\left(\frac{\Delta k_{m,n} L}{2}\right) e^{i \Delta k_{m,n} L / 2} \delta_{m+n,\gamma+1} 
\label{eq:amps_w_phase}
\end{align}
Here, $A_{m=1,...,N}$ denote the comb line amplitudes, $A'_{q=1,...,2N-1}$ denote the upconverted amplitudes, and $\Delta k$ is the phase mismatch. This collapses to a single summation with bounds extracted from the following two conditions: 
\begin{align*}
&\text{1) } m \geq \max(1,\, q - N + 1) \text{ ensures } n = q - m + 1 \leq N,\\
&\text{2) } m \leq \min(N,\, q) \text{ ensures } m \leq N \text{ and } n \geq 1.
\end{align*}
As an approximation, we assume perfect phase matching $(\Delta k=0)$, since we choose comb line frequencies broadly within the phase matching peak of the PPLN waveguide. This yields:
\begin{equation}
    A'_q \propto
\sum_{m = \max(1,\, q - N + 1)}^{\min(N,\, q)} 
|A_m| |A_{q - m + 1}| \,  
e^{i\left(\phi_m + \phi_{q - m + 1}\right)}
\end{equation}
For the purposes of this method, we have expressed the input fields in terms of magnitudes and phases.
Finally, we express in terms of intensities $I \propto \bigl|A\bigr|^2$ for input and measurement, yielding the formula for a physical upconversion network layer:
\begin{equation}
I'_{q}\propto\left\lvert{\sum_{m = \max(1,\, q - N + 1)}^{\min(N,\, q)} 
\sqrt{I_{m}} \sqrt{I_{q - m + 1}} \,  
e^{i\left(\phi_m + \phi_{q - m + 1}\right)}}\right\rvert^2
\label{eq:physics_model}
\end{equation}
For $q=1,...,2N-1$. This holds for the full range of comb lines, as well as for isolated intraband interactions.

We utilize Equation (\ref{eq:physics_model}) for the training algorithm. In order to backpropagate gradients through the physical layer, we apply physics-aware training (PAT) \cite{Wright2022}. For each training step, the forward pass of the network is conducted through the physical layer. The backward pass is calculated through a traditional function that simulates the physical process using Eq. (\ref{eq:physics_model}). In PyTorch, this is accomplished with a custom Function class with different \texttt{forward()} and \texttt{backward()} methods. This allows the network to propagate the gradient back through the mathematical model. As long as the model is relatively close to the experimental results, even if the gradient calculation is imperfect, the network will still converge.

\section{Experimental Setup}

\begin{figure}[pos=h]
    \centering
    \begin{tikzpicture}[font=\sffamily\scriptsize,>=Latex]

  \node (setup) at (0cm,-2.5cm)
    {
\begin{circuitikz}[scale=0.5, transform shape]
\tikzstyle{every node}=[font=\fontsize{18.2pt}{23.7pt}\selectfont]
\node (tikzmaker) [shift={(1.5625, -0.9375)}] at (16.5,13.875) {\includegraphics[width=3.125cm]{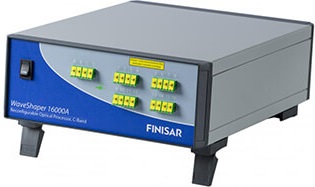}};
\node (tikzmaker) [shift={(1.5625, -1.1875)}] at (9.875,14.25) {\includegraphics[width=3.125cm]{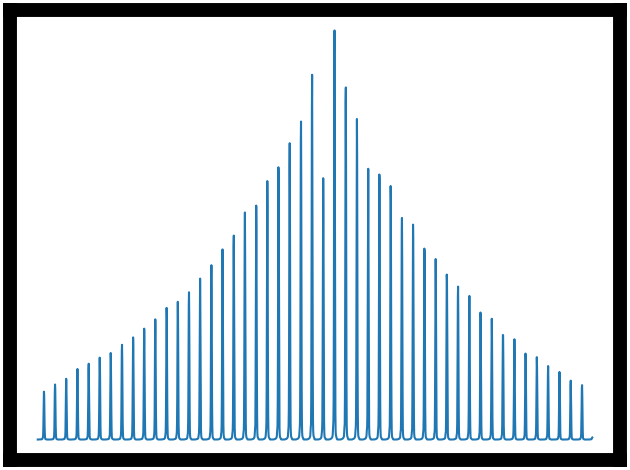}};
\node (tikzmaker) [shift={(1.5, -0.4375)}] at (10.875,11.125) {\includegraphics[width=3cm]{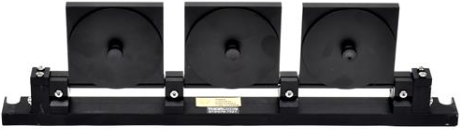}};
\node (tikzmaker) [shift={(1.875, -1.0625)}] at (16.5,9.25) {\includegraphics[width=3.75cm]{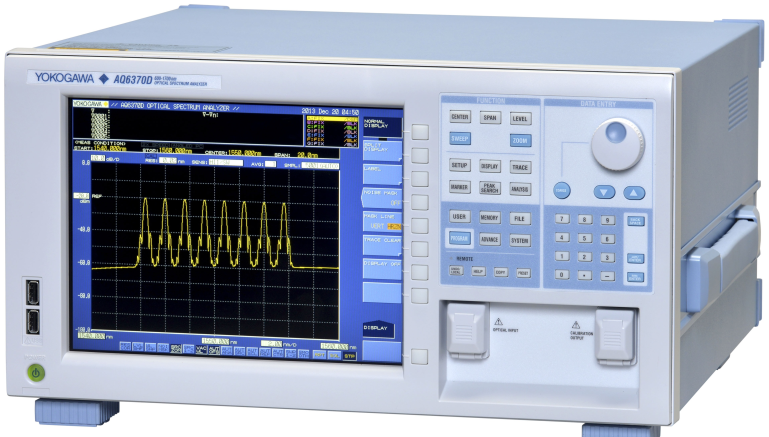}};
\draw (16.875,10.75) to[amp] (14.125,10.75);
\draw [-{Stealth[scale=1.5]}, ] (12.875,13.125) -- (14.75,13.125);
\draw [short] (14.75,13.125) -- (16.625,13.125);
\draw [-{Stealth[scale=1.5]}, ] (18.125,12.625) -- (18.125,11.25);
\draw  (18.125,11.375) -- (18.125,10.75) -- (16.875,10.75);
\draw [-{Stealth[scale=1.5]}, ] (14.125,10.75) -- (13.625,10.75);
\draw [ -{Stealth[scale=1.5]}] (11.125,10.75) -- (9.75,10.75) -- (9.75,8.875) -- (9.75,8.625);
\draw  (9.75,8.625) -- (9.75,8.25) -- (10.25,8.25);
\draw [-{Stealth[scale=1.5]}, ] (15.375,8.25) -- (16.5,8.25);
\draw  (11.25,9.25) rectangle (11.625,7.25);
\draw [ fill={rgb,255:red,0; green,0; blue,0}, fill opacity=0.32] (11.625,9.25) rectangle (12,7.25);
\node [font=\fontsize{13.1pt}{17.0pt}\selectfont, inner xsep=0.080cm, inner ysep=0.085cm, rounded corners=0.020cm] at (11.375,14.625) {Comb Source};
\node [font=\fontsize{13.1pt}{17.0pt}\selectfont, inner xsep=0.080cm, inner ysep=0.085cm, rounded corners=0.020cm] at (18,14.25) {Waveshaper};
\node [font=\fontsize{13.1pt}{17.0pt}\selectfont, inner xsep=0.080cm, inner ysep=0.085cm, rounded corners=0.020cm] at (15.75,11.5) {EDFA};
\node [font=\fontsize{13.1pt}{17.0pt}\selectfont, inner xsep=0.080cm, inner ysep=0.085cm, rounded corners=0.020cm] at (12.375,11.5) {FPC};
\node [font=\fontsize{13.1pt}{17.0pt}\selectfont, inner xsep=0.080cm, inner ysep=0.085cm, rounded corners=0.020cm] at (13,9.625) {PPLN Waveguide};
\node [font=\fontsize{13.1pt}{17.0pt}\selectfont, inner xsep=0.080cm, inner ysep=0.085cm, rounded corners=0.020cm] at (18.375,9.625) {OSA};
\node (tikzmaker) [shift={(1.75, -1.75)}] at (20,12.875) {\includegraphics[width=3.5cm]{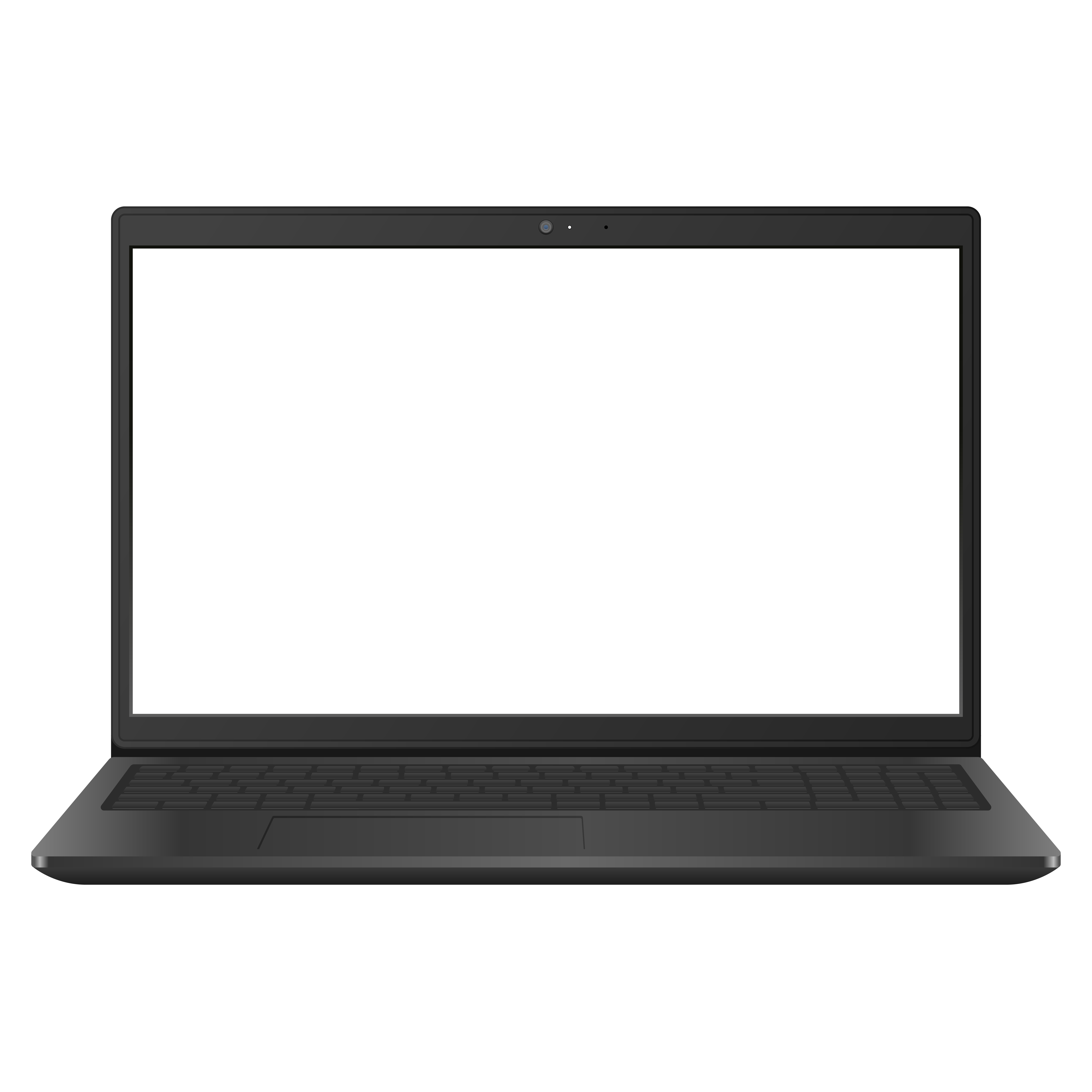}};
\draw [ color={rgb,255:red,157; green,0; blue,0}, draw opacity=1 , -{Stealth[scale=1.5]}] (21.625,12.25) -- (21.625,13.25) -- (19.75,13.25);
\draw [ color={rgb,255:red,157; green,0; blue,0}, draw opacity=1 , -{Stealth[scale=1.5]}] (20.25,8.25) -- (21.625,8.25) -- (21.625,9.875);
\node [font=\fontsize{13.1pt}{17.0pt}\selectfont, color={rgb,255:red,181; green,63; blue,63}, text opacity=1, , inner xsep=0.080cm, inner ysep=0.085cm, rounded corners=0.020cm] at (20.75,13.625) {Input};
\node [font=\fontsize{13.1pt}{17.0pt}\selectfont, color={rgb,255:red,181; green,63; blue,63}, text opacity=1, , inner xsep=0.080cm, inner ysep=0.085cm, rounded corners=0.020cm] at (21,7.875) {Output};
\draw  (12,9.25) rectangle (12.375,7.25);
\draw [ fill={rgb,255:red,0; green,0; blue,0}, fill opacity=0.32] (12.375,9.25) rectangle (12.75,7.25);
\draw  (12.75,9.25) rectangle (13.125,7.25);
\draw [ fill={rgb,255:red,0; green,0; blue,0}, fill opacity=0.32] (13.125,9.25) rectangle (13.5,7.25);
\draw  (13.5,9.25) rectangle (13.875,7.25);
\draw [ fill={rgb,255:red,0; green,0; blue,0}, fill opacity=0.32] (13.875,9.25) rectangle (14.25,7.25);
\draw  (14.25,9.25) rectangle (14.625,7.25);
\draw [ fill={rgb,255:red,0; green,0; blue,0}, fill opacity=0.32] (14.625,9.25) rectangle (15,7.25);
\node (tikzmaker) [shift={(2.5625, -0.8125)}] at (10.375,9) {\includegraphics[width=5.125cm]{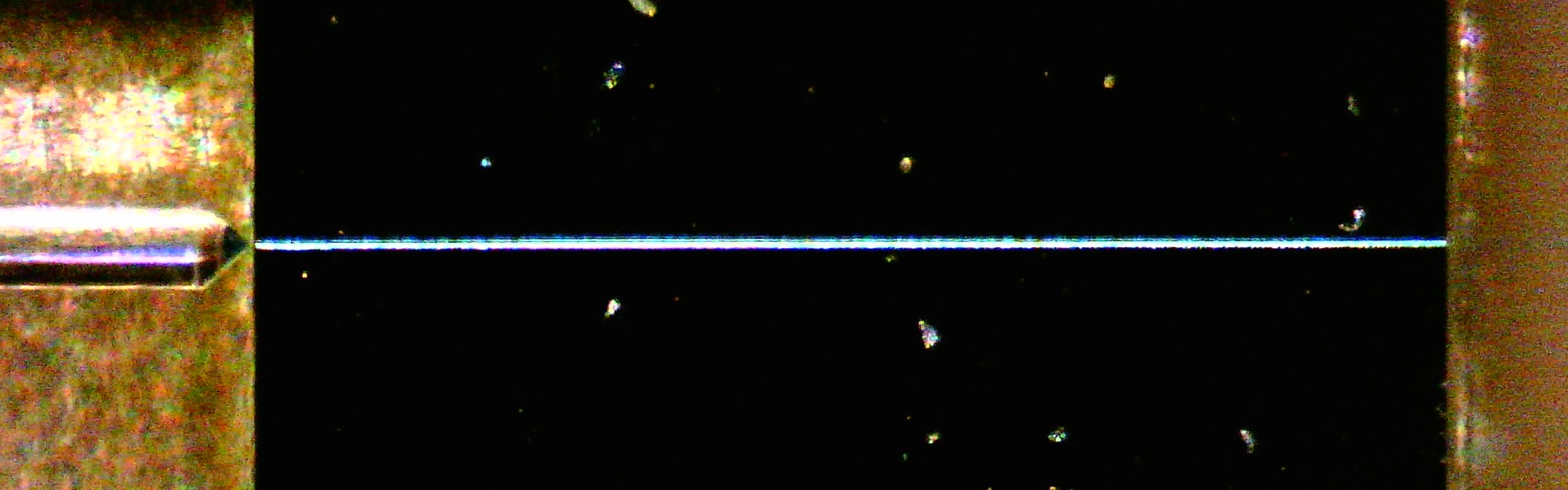}};
\node (tikzmaker) [shift={(1.25, -0.625)}] at (20.5,11.875) {\includegraphics[width=2.5cm]{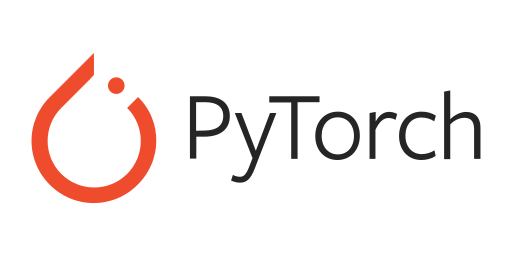}};
\end{circuitikz}
};

\node (phasematching)[inner sep=0] at (-0.5cm,-7.5cm)
    {\includegraphics[width=5.5cm]{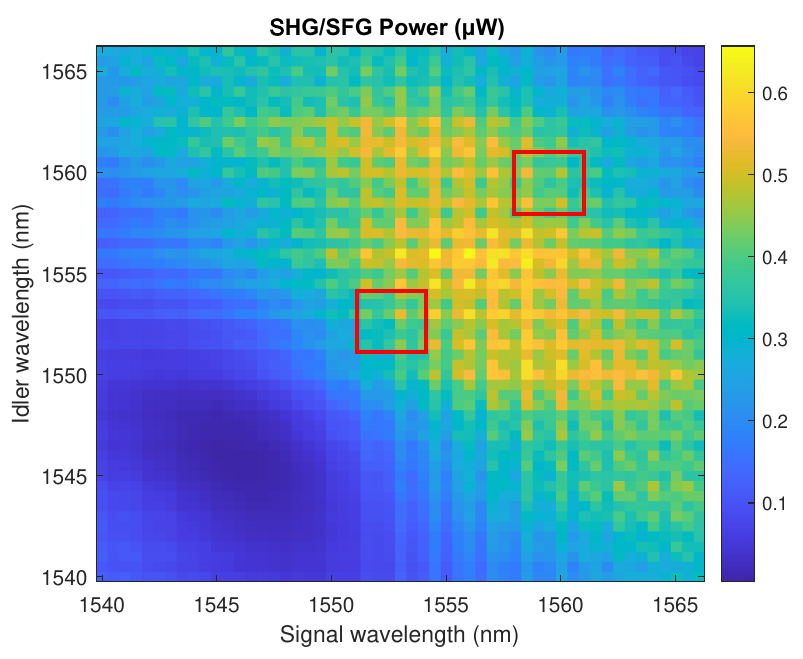}};
    \node[left =0.2cm of setup, yshift=15mm] {(a)};
    \node[left =0.2cm of phasematching, yshift=15mm] {(b)};

\end{tikzpicture}
    \caption{(a) Experimental setup. An erbium-doped fiber amplifier (EDFA) and a fiber polarization controller (FPC) ensure sufficient power and proper polarization for nonlinear mixing. Optical and electrical connections are shown in black and red, respectively. (b) Phase-matching characteristics of the waveguide for two input wavelengths. Red boxes indicate the intraband interaction regions for the two-band scheme.}
    \label{fig:setup}
\end{figure}
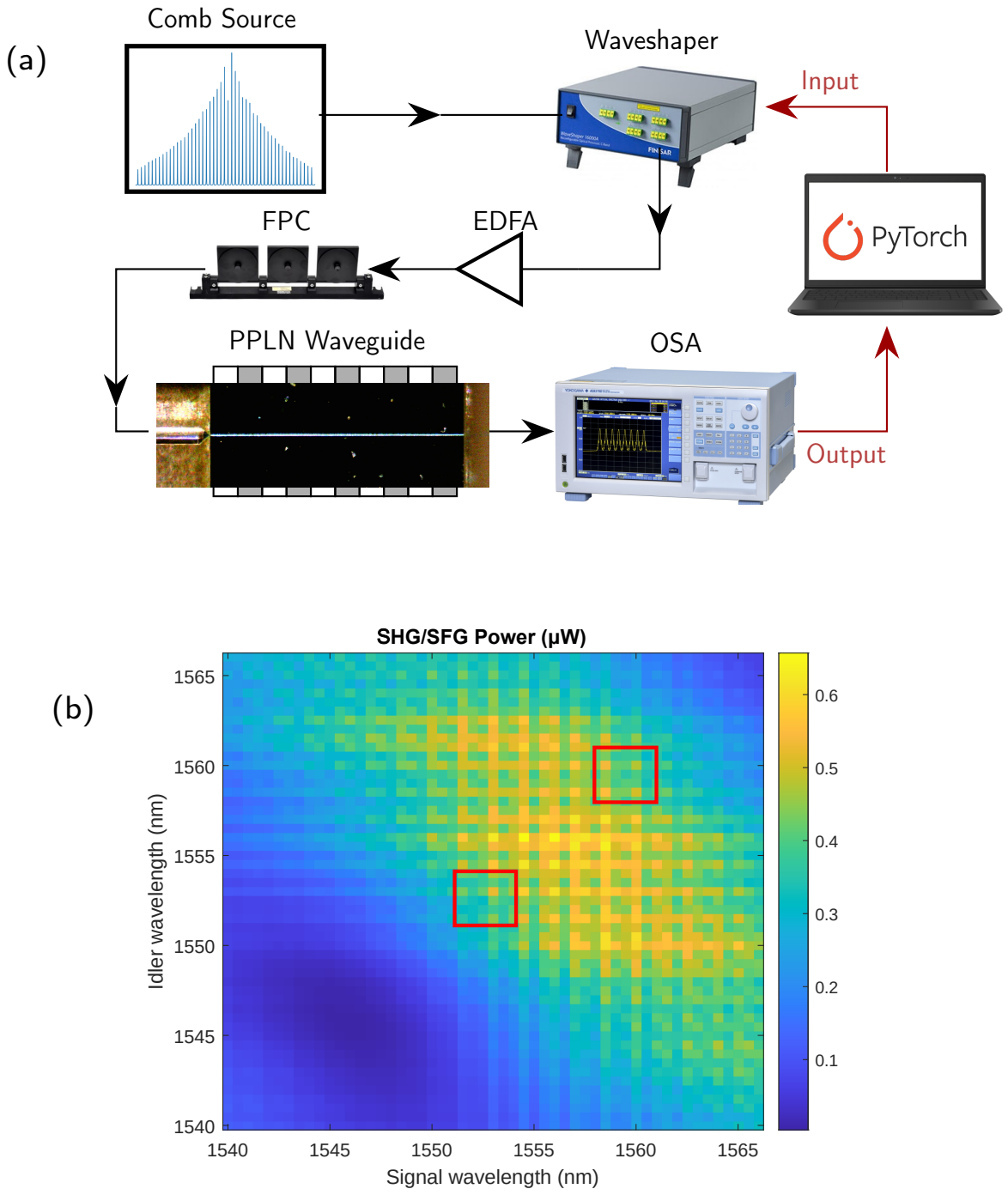

The experimental setup is illustrated in Fig.~\ref{fig:setup}(a). It consists of a comb-line source, a programmable waveshaper (Finisar 16000A), a home-built nanophotonic periodically poled lithium niobate (PPLN) waveguide \cite{Chen:19,Lopez:26}, and a Yokogawa AQ6370D optical spectrum analyzer (OSA). The comb-line source generates up to 100 stable comb lines with a spacing of 25 GHz \cite{Kato2005, Kovacich2000, PhysRevApplied.19.044070}. We select 50 comb lines centered at 1556 nm and spanning approximately 10 nm, corresponding roughly to the phase-matching bandwidth of the waveguide, as shown in Fig.~\ref{fig:setup}(b). The waveshaper independently programs the amplitude and phase of each comb line to encode the neural-network inputs and weights. The resulting optical field is then coupled into the PPLN waveguide, where nonlinear frequency conversion performs the optical computation. The upconverted output spectrum is measured using the OSA. Further details of the comb-line generation are provided in our previous work \cite{Lopez:26}.

\section{Phase Flattening}

\begin{figure*}[pos=h]
\centering

    \begin{subfigure}[t]{0.4\textwidth}
        \centering
        \begin{overpic}[width=\linewidth] {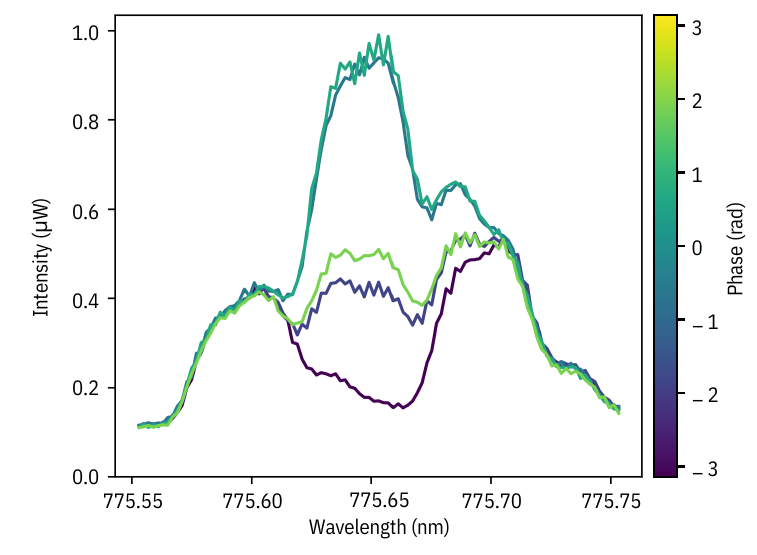}
            \put(0, 60){(a)}
        \end{overpic}


    \end{subfigure}
\hspace{2mm}
	\begin{subfigure}[t]{0.4\textwidth}
	\centering
	\begin{overpic}[width=\linewidth]{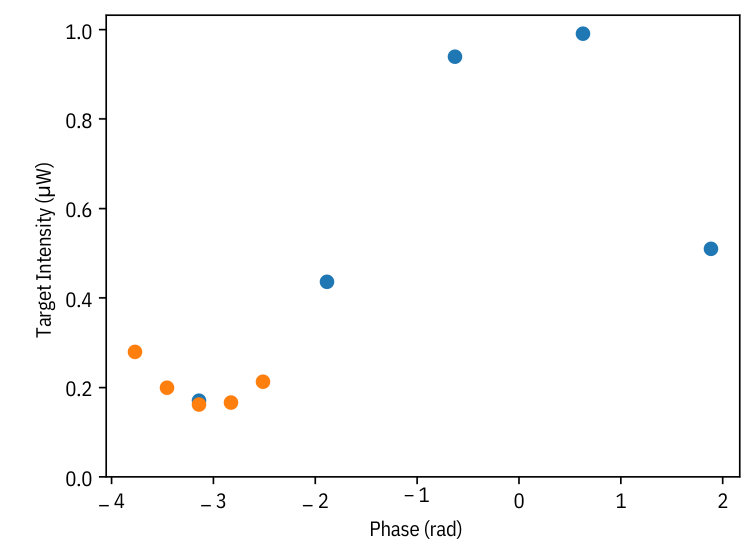}
        \put(55,20){\tiny Detected minimum at $\phi=-3.14$}
        \put(55,16){\tiny Optimal offset $\phi_\text{offset}=0.0$}
        \put(0, 60){(b)}

    \end{overpic}
\end{subfigure}

\caption{(a) Upconverted spectrum around target frequency (here 775.652nm) with various phase offsets applied to a subject comb line, producing either construction or destruction. (b) Intensity at the target frequency versus applied phase, for a broad sweep and a narrowed sweep around the minimum.}
\label{fig:phase_sweep}
\end{figure*}

In this section, we introduce a comb-line phase-flattening technique. It compensates for frequency-dependent phase variations across the comb lines. In our experiment, the comb-line source does not initially produce a flat phase profile. Instead, the phase follows a nontrivial pattern determined by the device's internal parameters. Additional phase variations arise from propagation through optical fibers and fiber polarization controllers (FPCs). These effects can distort the relative phases of the comb lines. Thus it is necessary to empirically find a phase compensation profile to ensure the terms $\sum_{m, n} A_m A_n$ are constructive when no extra phase is applied, otherwise the upconversion will be unpredictable and PAT will fail to estimate appropriate gradients. To solve this, we devise a procedure to find this profile using feedback from the upconverted spectrum. By selecting sets of three or four comblines such that there is a target frequency with two summation terms, we can sweep the phase of a single subject comb line to find a compensation that makes them construct. This process is illustrated in Fig. \ref{fig:phase_sweep}. We can then systematically ensure all comb lines construct, as detailed in Algorithm \ref{algo:phase}. This is done in a breadth-first search (BFS) pattern to reduce the accumulated error of chained alignment steps. In practice, we search for the phase that yields minimum intensity at this frequency and add $\pi$, as this resolves a narrower valley to search for in the face of noise rather than the peak around maximum. To save on lengthy OSA measurements, sweeps are performed with a sparse 5 point search across $[-\pi, \pi)$, then a denser search in $[\text{min}-\frac{\pi}{5}, \text{min}+\frac{\pi}{5}]$.

\begin{algorithm}
\caption{Finding the optimal phase offset vector}
\begin{algorithmic}[1]
\State$\boldsymbol{\phi_\text{offset}} \gets \mathbf{0}$ 
\Procedure{FindOffsetsForRange}{$i_{\text{start}}, i_{\text{end}}$}
\State$\boldsymbol{C} \gets [i_{\text{start}}, i_{\text{start}}+1]$ 
\While{$|C| < i_{\text{end}} - i_{\text{start}}$}
    \For{$(i,j,k) \in \boldsymbol{C} \times \boldsymbol{C} \times \boldsymbol{C}$}
    \State $s \gets  i+j-k$
	\If{$s \in [i_{\text{start}},\, i_{\text{end}}) \;\land\; s \notin \boldsymbol{C}$} 
	    \State Apply comb lines $\{i, j, k, s\}$ with $\boldsymbol{\phi_\text{offset}}$
    	    \State $\boldsymbol{\phi_\text{offset}}[s] \gets {\pi+\arg\min_{\boldsymbol{\phi_\text{offset}}[s] \in [-\pi. \pi)} I'_{i+j}}$ 
	    \State $\boldsymbol{C} \gets \boldsymbol{C} \cup \{s\}$
	\EndIf
\EndFor
\EndWhile
\State $\boldsymbol{\phi}_{\text{offset}} \gets \left(\boldsymbol{\phi}_{\text{offset}} \bmod 2\pi\right) - \pi$
\EndProcedure
\end{algorithmic}
\label{algo:phase}
\end{algorithm}

The algorithm begins by initializing a calibrated set $\boldsymbol{C}$ with the first two comb lines in the range, to which all others will be aligned. The offset vector is initialized to $\boldsymbol{0}$. It then generates all potential calibration steps $(i, j, k, s)$ such that $i, j, k$ are in $\boldsymbol{C}$, $s$ still needs to be calibrated, and $i+j=s+k$. This ensures a two-termed amplitude summation. Note that $i, j, k$ need not be unique. For each of these steps, the lines and the current phase vector are applied with the wave shaper, and the phase of $s$ is swept to find the minimum intensity at the target frequency. When all available steps have been performed, the new calibrated set is used to generate the next round of options, until the full range is calibrated.

Experimental demonstration of the algorithm is provided in Section \ref{sec:results}. We add the resultant offsets to the layer activation phase profile during model operation, to reduce the PAT gradient error and improve training performance.

\section{Training}
We next describe the operation of the system as a neural network layer and the associated training procedure. Starting with some N-dimensional activation vector $\textbf{x}=[x_1, ..., x_N] \in [-1, 1]^N$, we construct an intensity and phase profile for the waveshaper, $I \in [0, 1]^N$ and $\Phi \in \mathbb{R}^N$ defined as:
\begin{align}
\label{IPprofile}
&I_m=|x_m|\in [0, 1] \\
&\Phi_m=
\begin{cases}
|x_m| \phi_m, &  x_m \ge 0,\\
|x_m| \phi_m + \pi, &  x_m < 0.
\end{cases}
\end{align}
where $\phi_m$ are learned parameters. $I_m$ is an attenuation factor for each comb line, representing the proportion of the maximum intensity passed through. This restricts the range of allowed input activation values. We retain sign information through a $\pi$ phase shift. Because the intensities of the generated comb lines decline with separation from the center frequency, we apply additional attenuation to equalize them, based on a set of reference intensities measured during initial calibration.
The profiles are concatenated into full intensity and phase profiles and are sent to the waveshaper, and the resulting intraband upconversion intensities $I'\in \mathbb{R}_+^{2N-1}$ are measured by the OSA. The results for each band are divided by a normalization value $I'_{norm}$, which is the maximum measured intensity on that band when all comb lines are in phase with coefficients set to 1. This loosely bounds the outputs to $[0, 1]$. The normalized activations are then passed onto the rest of the network. Normalization constants for each band are remeasured after every training epoch, to account for phase matching-induced conversion efficiency differences and gradual power losses due to decoupling.

Because OSA sweeps take significant amounts of time, narrower sweeps are performed across the relevant bands while skipping over the interband regions. Though measurement is performed sequentially in our setup, the analog computation still occurs entirely concurrently. The time delay of OSA sweeps is the primary contributor for our lengthy training and operation times, and could be circumvented with a diffraction-grating parallel detection scheme or another similar technique in an optimized future system \cite{Ryckeboer:13}.

\begin{figure}[pos=h]
    \centering
    \begin{tikzpicture}[font=\sffamily\scriptsize,>=Latex]
    \node (model)[anchor=north west,inner sep=0] at (3.5cm,0cm)
    {\scalebox{0.67}{%
        \begin{tikzpicture}

\tikzset{
    every node/.style={
        font=\normalfont
    }
}
\draw [ fill={rgb,255:red,255; green,233; blue,204}, fill opacity=1, rounded corners = 5.4] (6.125,9.625) rectangle (11.5,7.25);
\node[anchor=center, align=center, inner xsep=0.080cm, inner ysep=0.085cm, rounded corners=0.020cm] at (8.8125,8.4375) {\fontsize{18.2pt}{23.7pt}\selectfont PAT};
\draw [ fill={rgb,255:red,255; green,204; blue,204}, fill opacity=1, rounded corners = 5.4] (9.625,8.875) rectangle (11.125,8.125);
\node[anchor=center, align=center, inner xsep=0.080cm, inner ysep=0.085cm, rounded corners=0.020cm] at (10.375,8.5) {\fontsize{8.0pt}{10.4pt}\selectfont Parallel \\ SFG};
\draw [ fill={rgb,255:red,255; green,204; blue,204}, fill opacity=1, rounded corners = 5.4] (6.5,8.875) rectangle (8,8.125);
\node[anchor=center, align=center, inner xsep=0.080cm, inner ysep=0.085cm, rounded corners=0.020cm] at (7.25,8.5) {\fontsize{8.0pt}{10.4pt}\selectfont Digital \\ Model};
\draw [ fill={rgb,255:red,205; green,255; blue,205}, fill opacity=1, rounded corners = 5.4] (11.875,6.375) rectangle (13.875,5.375);
\node[anchor=center, align=center, inner xsep=0.080cm, inner ysep=0.085cm, rounded corners=0.020cm] at (12.875,5.875) {\fontsize{11.9pt}{15.5pt}\selectfont LN};
\draw [ fill={rgb,255:red,224; green,222; blue,255}, fill opacity=1, rounded corners = 5.4] (11.875,5.375) rectangle (13.875,4.375);
\node[anchor=center, align=center, inner xsep=0.080cm, inner ysep=0.085cm, rounded corners=0.020cm] at (12.875,4.875) {\fontsize{11.9pt}{15.5pt}\selectfont FC};
\node [font=\fontsize{14.8pt}{19.2pt}\selectfont, inner xsep=0.080cm, inner ysep=0.085cm, rounded corners=0.020cm] at (7.075,14.5) {$x_2$};
\node [font=\fontsize{14.8pt}{19.2pt}\selectfont, inner xsep=0.080cm, inner ysep=0.085cm, rounded corners=0.020cm] at (9.825,14.5) {$x_3$};
\node [font=\fontsize{14.8pt}{19.2pt}\selectfont, inner xsep=0.080cm, inner ysep=0.085cm, rounded corners=0.020cm] at (4.325,14.5) {$x_1$};
\draw [ fill={rgb,255:red,224; green,222; blue,255}, fill opacity=1, rounded corners = 5.4] (11.875,13.75) rectangle (13.875,12.75);
\node[anchor=center, align=center, inner xsep=0.080cm, inner ysep=0.085cm, rounded corners=0.020cm] at (12.875,13.25) {\fontsize{11.9pt}{15.5pt}\selectfont FC};
\draw [ fill={rgb,255:red,205; green,255; blue,205}, fill opacity=1, rounded corners = 5.4] (11.875,12.75) rectangle (13.875,11.75);
\node[anchor=center, align=center, inner xsep=0.080cm, inner ysep=0.085cm, rounded corners=0.020cm] at (12.875,12.25) {\fontsize{11.9pt}{15.5pt}\selectfont Max-Scale};
\draw [ fill={rgb,255:red,255; green,251; blue,204}, fill opacity=1, rounded corners = 5.4] (11.875,11.75) rectangle (12.875,10.75);
\node[anchor=center, align=center, inner xsep=0.080cm, inner ysep=0.085cm, rounded corners=0.020cm] at (12.375,11.25) {\fontsize{16.3pt}{8.1pt}\selectfont $I$};
\draw [ fill={rgb,255:red,255; green,251; blue,204}, fill opacity=1, rounded corners = 5.4] (12.875,11.75) rectangle (13.875,10.75);
\node[anchor=center, align=center, inner xsep=0.080cm, inner ysep=0.085cm, rounded corners=0.020cm] at (13.375,11.25) {\fontsize{16.3pt}{8.1pt}\selectfont $\Phi$};
\node [font=\fontsize{14.8pt}{19.2pt}\selectfont, inner xsep=0.080cm, inner ysep=0.085cm, rounded corners=0.020cm] at (12.575,14.5) {$x_4$};
\draw [-{Stealth[scale=1.5]}, ] (12.875,14.125) -- (12.875,13.625);
\draw  (4.125,10.75) |- (4.625,10.375);
\draw  (5.125,10.75) |- (4.625,10.375);
\draw  (6.875,10.75) |- (7.375,10.375);
\draw  (7.875,10.75) |- (7.375,10.375);
\draw  (9.625,10.75) |- (10.125,10.375);
\draw  (10.625,10.75) |- (10.125,10.375);
\draw  (12.375,10.75) |- (12.875,10.375);
\draw  (13.375,10.75) |- (12.875,10.375);
\draw [-{Stealth[scale=1.5]}, ] (12.875,10.125) -| (10.875,9);
\draw [-{Stealth[scale=1.5]}, ] (10.125,10.125) -| (10.5,9);
\draw [-{Stealth[scale=1.5]}, ] (7.375,10) -| (10.125,9);
\draw [-{Stealth[scale=1.5]}, ] (4.625,9.875) -| (9.75,9);
\draw  (4.625,10.375) -- (4.625,9.875);
\draw  (7.375,10.375) -- (7.375,10);
\draw  (10.125,10.375) -- (10.125,10.125);
\draw  (12.875,10.375) -- (12.875,10.125);
\draw [ fill={rgb,255:red,224; green,222; blue,255}, fill opacity=1, rounded corners = 5.4] (9.125,13.75) rectangle (11.125,12.75);
\node[anchor=center, align=center, inner xsep=0.080cm, inner ysep=0.085cm, rounded corners=0.020cm] at (10.125,13.25) {\fontsize{11.9pt}{15.5pt}\selectfont FC};
\draw [ fill={rgb,255:red,205; green,255; blue,205}, fill opacity=1, rounded corners = 5.4] (9.125,12.75) rectangle (11.125,11.75);
\node[anchor=center, align=center, inner xsep=0.080cm, inner ysep=0.085cm, rounded corners=0.020cm] at (10.125,12.25) {\fontsize{11.9pt}{15.5pt}\selectfont Max-Scale};
\draw [ fill={rgb,255:red,255; green,251; blue,204}, fill opacity=1, rounded corners = 5.4] (9.125,11.75) rectangle (10.125,10.75);
\node[anchor=center, align=center, inner xsep=0.080cm, inner ysep=0.085cm, rounded corners=0.020cm] at (9.625,11.25) {\fontsize{16.3pt}{8.1pt}\selectfont $I$};
\draw [ fill={rgb,255:red,255; green,251; blue,204}, fill opacity=1, rounded corners = 5.4] (10.125,11.75) rectangle (11.125,10.75);
\node[anchor=center, align=center, inner xsep=0.080cm, inner ysep=0.085cm, rounded corners=0.020cm] at (10.625,11.25) {\fontsize{16.3pt}{8.1pt}\selectfont $\Phi$};
\draw [-{Stealth[scale=1.5]}, ] (10.125,14.125) -- (10.125,13.625);
\draw [ fill={rgb,255:red,224; green,222; blue,255}, fill opacity=1, rounded corners = 5.4] (6.375,13.75) rectangle (8.375,12.75);
\node[anchor=center, align=center, inner xsep=0.080cm, inner ysep=0.085cm, rounded corners=0.020cm] at (7.375,13.25) {\fontsize{11.9pt}{15.5pt}\selectfont FC};
\draw [ fill={rgb,255:red,205; green,255; blue,205}, fill opacity=1, rounded corners = 5.4] (6.375,12.75) rectangle (8.375,11.75);
\node[anchor=center, align=center, inner xsep=0.080cm, inner ysep=0.085cm, rounded corners=0.020cm] at (7.375,12.25) {\fontsize{11.9pt}{15.5pt}\selectfont Max-Scale};
\draw [ fill={rgb,255:red,255; green,251; blue,204}, fill opacity=1, rounded corners = 5.4] (6.375,11.75) rectangle (7.375,10.75);
\node[anchor=center, align=center, inner xsep=0.080cm, inner ysep=0.085cm, rounded corners=0.020cm] at (6.875,11.25) {\fontsize{16.3pt}{8.1pt}\selectfont $I$};
\draw [ fill={rgb,255:red,255; green,251; blue,204}, fill opacity=1, rounded corners = 5.4] (7.375,11.75) rectangle (8.375,10.75);
\node[anchor=center, align=center, inner xsep=0.080cm, inner ysep=0.085cm, rounded corners=0.020cm] at (7.875,11.25) {\fontsize{16.3pt}{8.1pt}\selectfont $\Phi$};
\draw [ fill={rgb,255:red,224; green,222; blue,255}, fill opacity=1, rounded corners = 5.4] (3.625,13.75) rectangle (5.625,12.75);
\node[anchor=center, align=center, inner xsep=0.080cm, inner ysep=0.085cm, rounded corners=0.020cm] at (4.625,13.25) {\fontsize{11.9pt}{15.5pt}\selectfont FC};
\draw [ fill={rgb,255:red,205; green,255; blue,205}, fill opacity=1, rounded corners = 5.4] (3.625,12.75) rectangle (5.625,11.75);
\node[anchor=center, align=center, inner xsep=0.080cm, inner ysep=0.085cm, rounded corners=0.020cm] at (4.625,12.25) {\fontsize{11.9pt}{15.5pt}\selectfont Max-Scale};
\draw [ fill={rgb,255:red,255; green,251; blue,204}, fill opacity=1, rounded corners = 5.4] (3.625,11.75) rectangle (4.625,10.75);
\node[anchor=center, align=center, inner xsep=0.080cm, inner ysep=0.085cm, rounded corners=0.020cm] at (4.125,11.25) {\fontsize{16.3pt}{8.1pt}\selectfont $I$};
\draw [ fill={rgb,255:red,255; green,251; blue,204}, fill opacity=1, rounded corners = 5.4] (4.625,11.75) rectangle (5.625,10.75);
\node[anchor=center, align=center, inner xsep=0.080cm, inner ysep=0.085cm, rounded corners=0.020cm] at (5.125,11.25) {\fontsize{16.3pt}{8.1pt}\selectfont $\Phi$};
\draw [-{Stealth[scale=1.5]}, ] (4.625,14.125) -- (4.625,13.625);
\draw [-{Stealth[scale=1.5]}, ] (7.375,14.125) -- (7.375,13.625);
\draw [ fill={rgb,255:red,205; green,255; blue,205}, fill opacity=1, rounded corners = 5.4] (9.125,6.375) rectangle (11.125,5.375);
\node[anchor=center, align=center, inner xsep=0.080cm, inner ysep=0.085cm, rounded corners=0.020cm] at (10.125,5.875) {\fontsize{11.9pt}{15.5pt}\selectfont LN};
\draw [ fill={rgb,255:red,224; green,222; blue,255}, fill opacity=1, rounded corners = 5.4] (9.125,5.375) rectangle (11.125,4.375);
\node[anchor=center, align=center, inner xsep=0.080cm, inner ysep=0.085cm, rounded corners=0.020cm] at (10.125,4.875) {\fontsize{11.9pt}{15.5pt}\selectfont FC};
\draw [ fill={rgb,255:red,205; green,255; blue,205}, fill opacity=1, rounded corners = 5.4] (6.375,6.375) rectangle (8.375,5.375);
\node[anchor=center, align=center, inner xsep=0.080cm, inner ysep=0.085cm, rounded corners=0.020cm] at (7.375,5.875) {\fontsize{11.9pt}{15.5pt}\selectfont LN};
\draw [ fill={rgb,255:red,224; green,222; blue,255}, fill opacity=1, rounded corners = 5.4] (6.375,5.375) rectangle (8.375,4.375);
\node[anchor=center, align=center, inner xsep=0.080cm, inner ysep=0.085cm, rounded corners=0.020cm] at (7.375,4.875) {\fontsize{11.9pt}{15.5pt}\selectfont FC};
\draw [ fill={rgb,255:red,205; green,255; blue,205}, fill opacity=1, rounded corners = 5.4] (3.625,6.375) rectangle (5.625,5.375);
\node[anchor=center, align=center, inner xsep=0.080cm, inner ysep=0.085cm, rounded corners=0.020cm] at (4.625,5.875) {\fontsize{11.9pt}{15.5pt}\selectfont LN};
\draw [ fill={rgb,255:red,224; green,222; blue,255}, fill opacity=1, rounded corners = 5.4] (3.625,5.375) rectangle (5.625,4.375);
\node[anchor=center, align=center, inner xsep=0.080cm, inner ysep=0.085cm, rounded corners=0.020cm] at (4.625,4.875) {\fontsize{11.9pt}{15.5pt}\selectfont FC};
\draw [ fill={rgb,255:red,255; green,233; blue,204}, fill opacity=1, rounded corners = 5.4] (6,2.375) rectangle (11.375,0);
\node[anchor=center, align=center, inner xsep=0.080cm, inner ysep=0.085cm, rounded corners=0.020cm] at (8.6875,1.1875) {\fontsize{18.2pt}{23.7pt}\selectfont Loss=$\sum$(BCE)};
\node [font=\fontsize{14.8pt}{19.2pt}\selectfont, inner xsep=0.080cm, inner ysep=0.085cm, rounded corners=0.020cm] at (7.075,3.7) {$y_2$};
\node [font=\fontsize{14.8pt}{19.2pt}\selectfont, inner xsep=0.080cm, inner ysep=0.085cm, rounded corners=0.020cm] at (9.825,3.7) {$y_3$};
\node [font=\fontsize{14.8pt}{19.2pt}\selectfont, inner xsep=0.080cm, inner ysep=0.085cm, rounded corners=0.020cm] at (4.325,3.7) {$y_1$};
\node [font=\fontsize{14.8pt}{19.2pt}\selectfont, inner xsep=0.080cm, inner ysep=0.085cm, rounded corners=0.020cm] at (12.575,3.7) {$y_4$};
\draw [-{Stealth[scale=1.5]}, ] (12.875,4.375) -- (12.875,3.875);
\draw [-{Stealth[scale=1.5]}, ] (10.125,4.375) -- (10.125,3.875);
\draw [-{Stealth[scale=1.5]}, ] (4.625,4.375) -- (4.625,3.875);
\draw [-{Stealth[scale=1.5]}, ] (7.375,4.375) -- (7.375,3.875);
\draw [-{Stealth[scale=1.5]}, ] (4.625,2.875) -| (6.625,2.5);
\draw [-{Stealth[scale=1.5]}, ] (7.375,3.125) -- (7.375,2.5);
\draw [-{Stealth[scale=1.5]}, ] (10.125,3.125) -- (10.125,2.5);
\draw [-{Stealth[scale=1.5]}, ] (12.875,2.875) -| (10.875,2.5);
\draw [-{Stealth[scale=1.5]}, ] (9.75,7) -| (4.625,6.375);
\draw [-{Stealth[scale=1.5]}, ] (10.125,6.875) -| (7.375,6.375);
\draw [-{Stealth[scale=1.5]}, ] (10.5,6.75) -| (10.125,6.375);
\draw [-{Stealth[scale=1.5]}, ] (10.875,6.75) -| (12.875,6.375);
\draw  (9.75,8) -- (9.75,7);
\draw  (10.125,8) -- (10.125,6.875);
\draw  (10.5,8) -- (10.5,6.75);
\draw [ color={rgb,255:red,199; green,0; blue,0}, draw opacity=1, -{Stealth[scale=1.5]}, ] (6.125,2.5) arc[start angle=-108.43, end angle=-198.43, radius=1.3835];
\draw [ color={rgb,255:red,199; green,0; blue,0}, draw opacity=1, -{Stealth[scale=1.5]}, ] (8.125,2.625) arc[start angle=-155.53, end angle=-194.94, radius=2.2319];
\draw [ color={rgb,255:red,199; green,0; blue,0}, draw opacity=1, -{Stealth[scale=1.5]}, ] (9.5,2.5) arc[start angle=-130.91, end angle=-220.91, radius=1.2406];
\draw [ color={rgb,255:red,199; green,0; blue,0}, draw opacity=1, -{Stealth[scale=1.5]}, ] (10.5,2.5) arc[start angle=-170.54, end angle=-260.54, radius=1.5207];
\draw [ color={rgb,255:red,199; green,0; blue,0}, draw opacity=1, -{Stealth[scale=1.5]}, ] (5.25,6.625) arc[start angle=-164.74, end angle=-254.74, radius=1.4252];
\draw [ color={rgb,255:red,199; green,0; blue,0}, draw opacity=1, -{Stealth[scale=1.5]}, ] (6.625,6.5) arc[start angle=-135.00, end angle=-225.00, radius=1.0607];
\draw [ color={rgb,255:red,199; green,0; blue,0}, draw opacity=1, -{Stealth[scale=1.5]}, ] (9,6.375) arc[start angle=-92.49, end angle=-182.49, radius=1.4389];
\draw [ color={rgb,255:red,199; green,0; blue,0}, draw opacity=1, -{Stealth[scale=1.5]}, ] (11.75,6.125) arc[start angle=-92.02, end angle=-144.13, radius=4.8383];
\draw [ color={rgb,255:red,199; green,0; blue,0}, draw opacity=1, -{Stealth[scale=1.5]}, ] (6.5,8.875) arc[start angle=-121.73, end angle=-179.56, radius=2.3731];
\draw [ color={rgb,255:red,199; green,0; blue,0}, draw opacity=1, -{Stealth[scale=1.5]}, ] (6.875,8.875) arc[start angle=-166.48, end angle=-234.63, radius=1.9060];
\draw [ color={rgb,255:red,199; green,0; blue,0}, draw opacity=1, -{Stealth[scale=1.5]}, ] (8.125,8.875) arc[start angle=138.28, end angle=88.82, radius=6.3557];
\draw [ color={rgb,255:red,199; green,0; blue,0}, draw opacity=1, -{Stealth[scale=1.5]}, ] (7.75,9) arc[start angle=157.62, end angle=96.99, radius=3.2693];
\node [font=\fontsize{12.1pt}{11.8pt}\selectfont, inner xsep=0.080cm, inner ysep=0.085cm, rounded corners=0.020cm] at (11.75,9.475) {Waveshaper profile};
\node [font=\fontsize{12.1pt}{11.8pt}\selectfont, inner xsep=0.080cm, inner ysep=0.085cm, rounded corners=0.020cm] at (11.75,7.5) {Intensity Spectrum};
\draw  (10.875,8) -- (10.875,6.75);
\node [font=\fontsize{10.1pt}{11.8pt}\selectfont, color={rgb,255:red,199; green,0; blue,0}, text opacity=1, , fill={rgb,255:red,255; green,255; blue,255}, fill opacity=1, text opacity=1, inner xsep=0.080cm, inner ysep=0.085cm, rounded corners=0.020cm] at (3.1,2.05) {Backpropagation};
\draw  (4.625,3.125) -- (4.625,2.875);
\draw  (12.875,3.125) -- (12.875,2.875);
\node [font=\fontsize{12.8pt}{13.8pt}\selectfont, inner xsep=0.080cm, inner ysep=0.085cm, rounded corners=0.020cm] at (12.85,1.5) {$I$: Intensity};
\node [font=\fontsize{13.2pt}{13.9pt}\selectfont, inner xsep=0.080cm, inner ysep=0.085cm, rounded corners=0.020cm] at (12.85,0.75) {$\Phi$: Phase};
        \end{tikzpicture}
    }};

\end{tikzpicture}
    \caption{Architecture of the parallel network in 4-band configuration. Forward propagation is indicated by black arrows, and backpropagation is by red arrows. Layer parameters are shared between bands, i.e. there is a single instance of each layer that is applied to every band individually.}
    \label{fig:layer}
\end{figure}
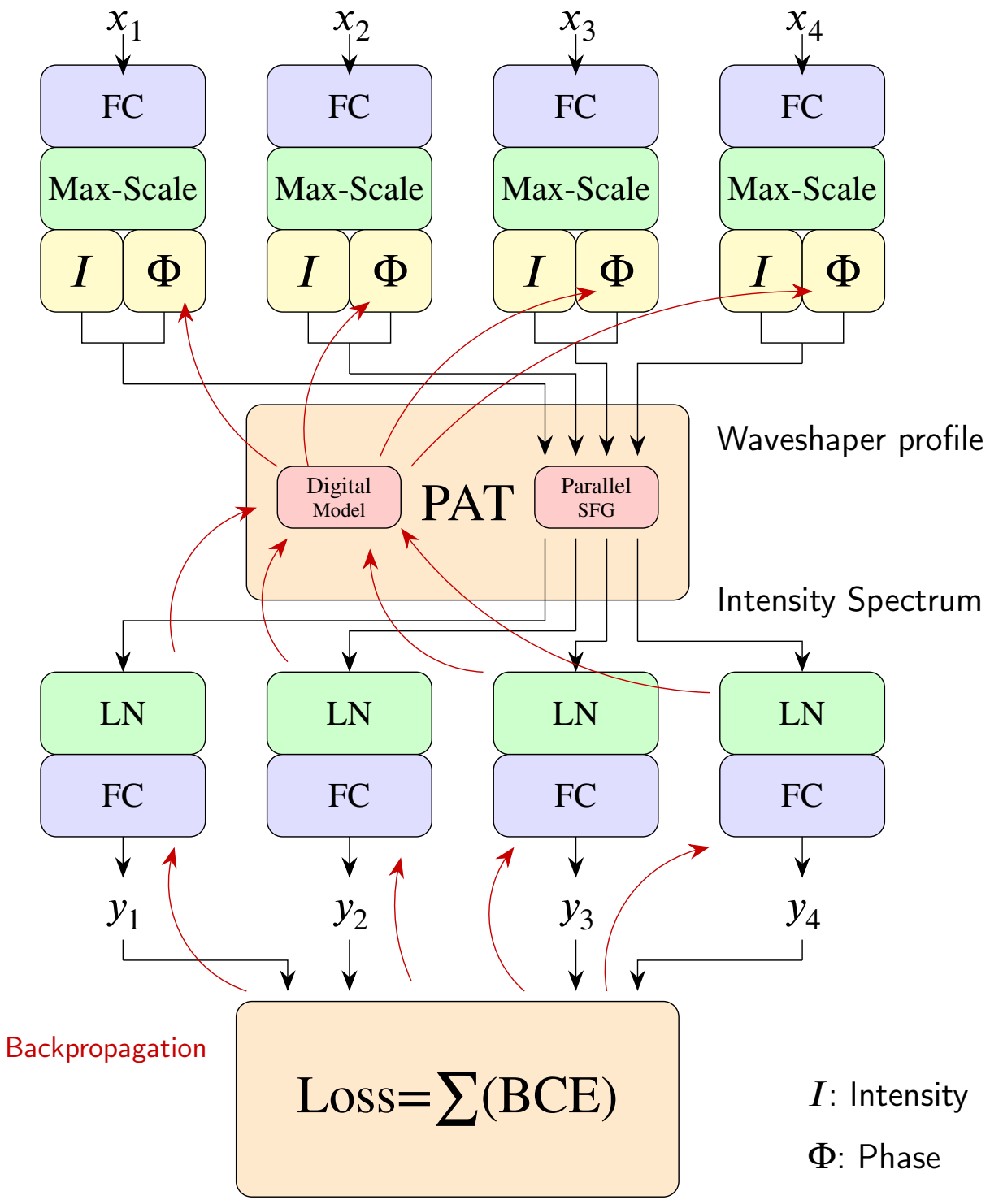

A diagram of the model operation is presented in Fig. \ref{fig:layer}. For each forward pass, one input point is passed in per operating band. The points are passed through a fully connected (FC) linear layer, and the resulting activations are absolute maximum-scaled $\left(\textbf{x}'=\frac{\textbf{x}}{\text{max}(|\textbf{x}|)}\right)$. Activations are converted into intensities and phases and the upconversion is measured and normalized as described above. The values then pass through a LayerNorm (LN) layer and second FC layer to resolve into class predictions. The loss of each forward pass is the sum of the losses of each band. In this way, we process 2 or 4 times as many data points per waveshaper-OSA cycle. This necessarily comes at a trade-off of fewer comb lines per band, thus smaller layer size, and imperfect symmetry between comb line bands introducing potential error.

One source of discrepancy between bands is the phase matching performance of the waveguide (Fig. \ref{fig:setup}(b)). From Eq. (\ref{eq:amps_w_phase}), variation in the $e^{i \Delta k_{m,n} L / 2}$ factor of each term affects how the complex amplitudes sum together. This introduces error into the physical calculation, but is not found to be detrimental to model performance. The $\text{sinc}\left(\frac{\Delta k_{m,n} L}{2}\right)$ conversion efficiency is primarily why we must normalize the intensities of the bands individually.

\section{Results and Analysis} \label{sec:results}

\begin{figure}[pos=h]
\centering

\begin{subfigure}{0.4\textwidth}
    \centering
    \begin{overpic}[width=\textwidth]
        {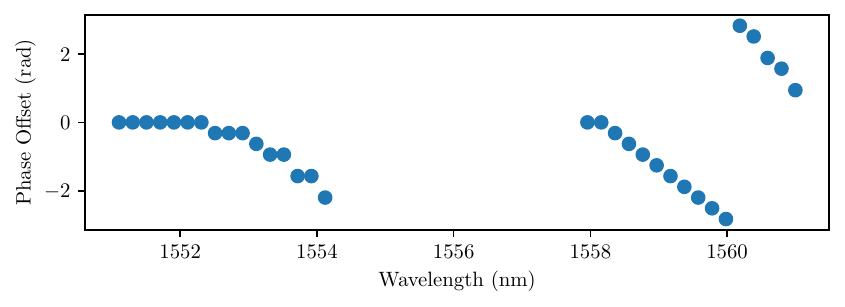}
        \put(0,40){(a)}
    \end{overpic}
\end{subfigure}
\par
\hspace{0.03\textwidth}
\begin{subfigure}[b]{0.37\textwidth}
    \centering
    \begin{overpic}[width=\textwidth]
        {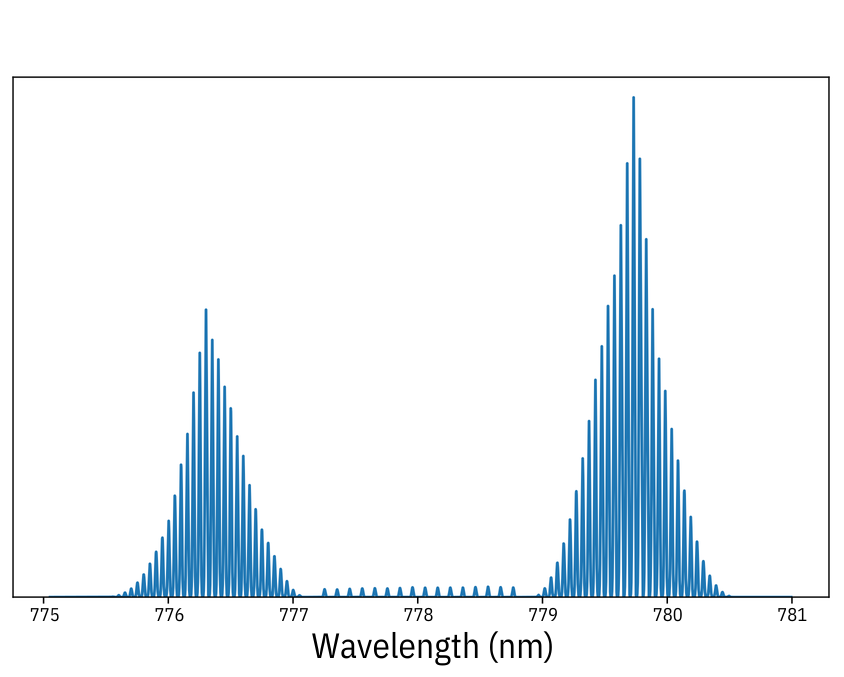}
        \put(-9,70){(b)}
    \end{overpic}
\end{subfigure}

\begin{subfigure}{0.4\textwidth}
    \centering
    \begin{overpic}[width=\textwidth]
        {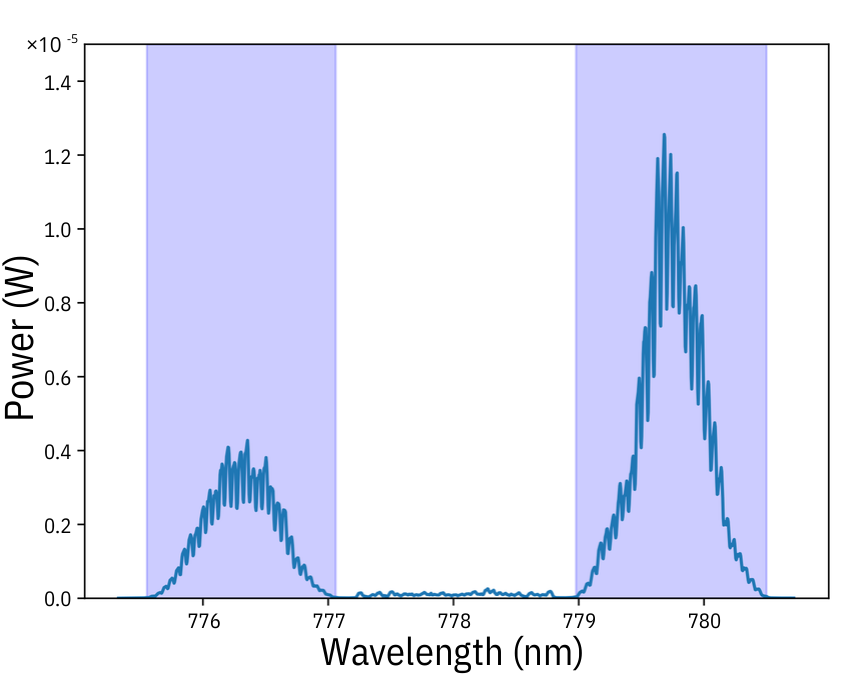}
        \put(0,80){(c)}
    \end{overpic}
\end{subfigure}
\begin{subfigure}[b]{0.4\textwidth}
    \centering
    \begin{overpic}[width=\textwidth]
        {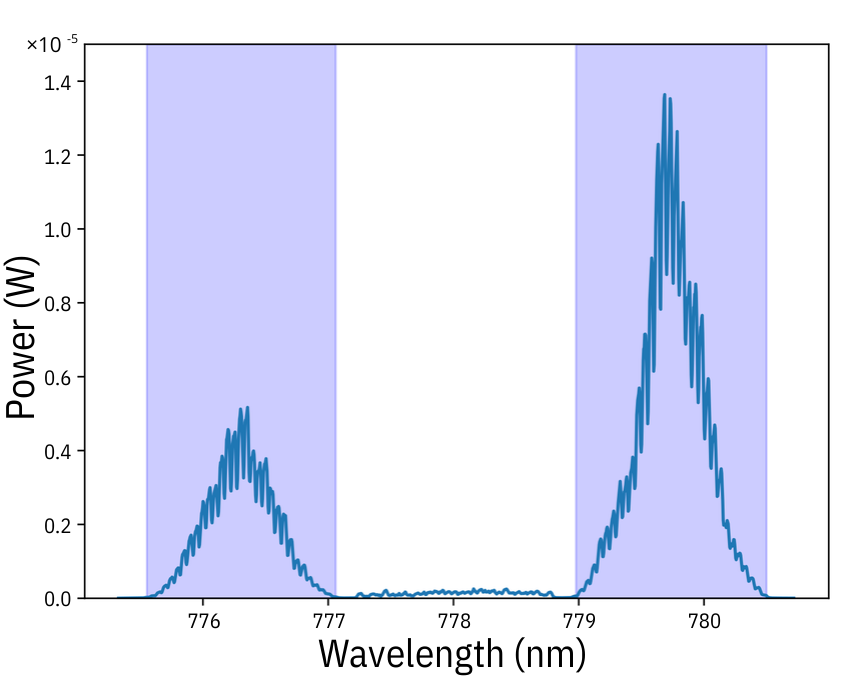}
        \put(0,80){(d)}
    \end{overpic}
\end{subfigure}

\caption{(a) Phase offset profile acquired by Algorithm \ref{algo:phase}. (b) Simulated ideal upconversion of two bands of comb lines with perfect phase. (c, d) Measured upconverted spectrum without and with corrective offsets respectively.}
\label{fig:phase_results}
\end{figure}

We now evaluate the experimental performance of the phase-flattening procedure and the training and testing of the optical network. An example profile generated by Algorithm \ref{algo:phase}, as well as a comparison of the upconversion fidelity, is given in Fig. \ref{fig:phase_results}. While the procedure was repeated before each training experiment, the profile in Fig. \ref{fig:phase_results} is characteristic of the typical pattern. Comparing the unmodified and phase-compensated upconverted spectra (Fig. \ref{fig:phase_results}(c, d)), the compensation induces higher maximum intensity, sharper peaks, and closer overall agreement with simulation (Fig. \ref{fig:phase_results}(b)).

Optical model training is demonstrated under two configurations, two-band and four-band. In both cases, we construct a single binary classifier model, with a single parameter set. We train on the Scikit-learn make-moons binary classification task, with a Binary Cross-Entropy (BCE) loss function and a Reduce-On-Plateau learning rate scheduler. Dataset sizes are 70 points per band with a 50\% training-test split, meaning 35 update steps per epoch and 35-point accuracy evaluation for each band. Points are randomly distributed between the bands every epoch.

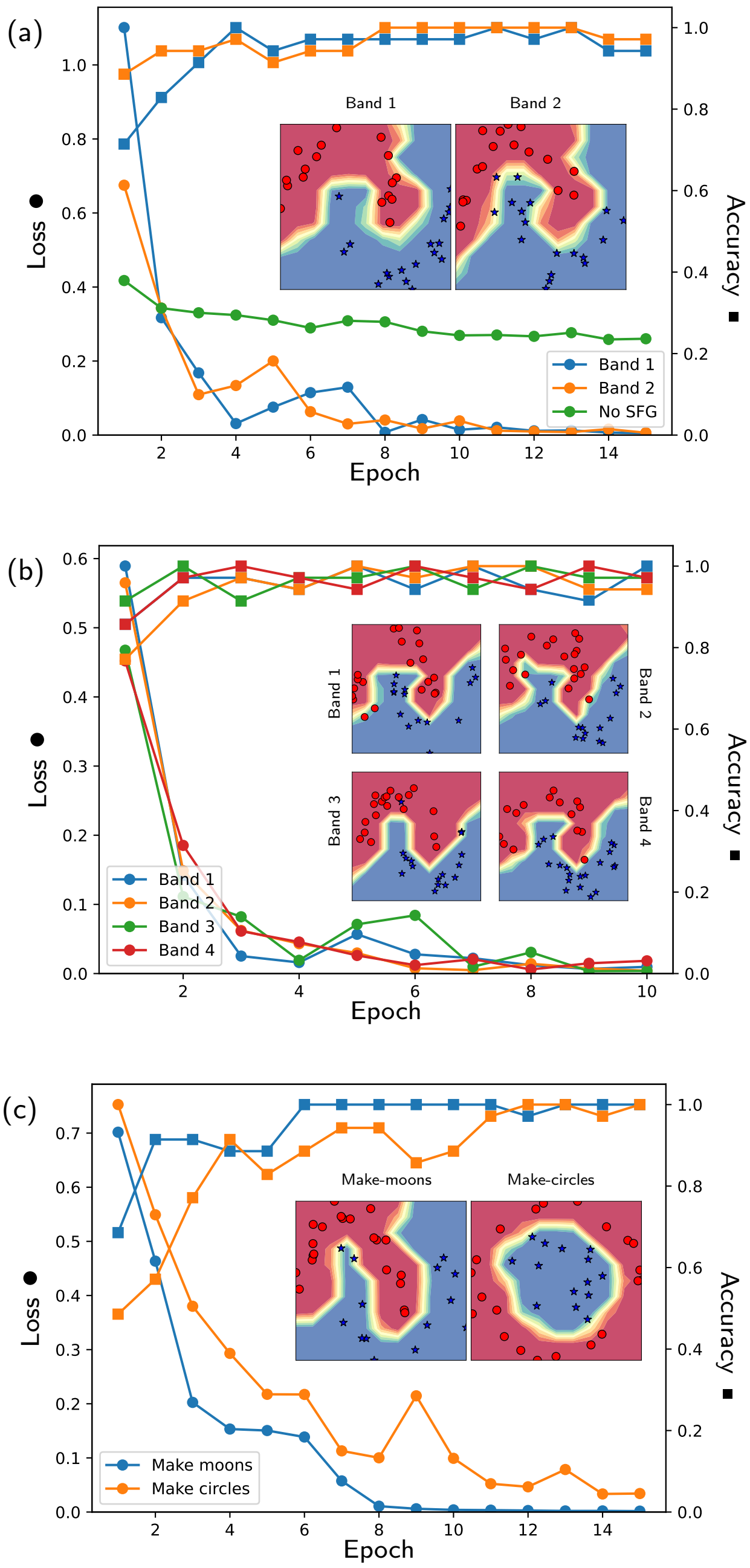
\begin{figure}[pos=h]
     \centering
    
    \begin{subfigure}{0.45\textwidth}
        \centering
        \begin{tikzpicture}
            \node[anchor=south west,inner sep=0] (main)
                {\includegraphics[width=\linewidth]
                {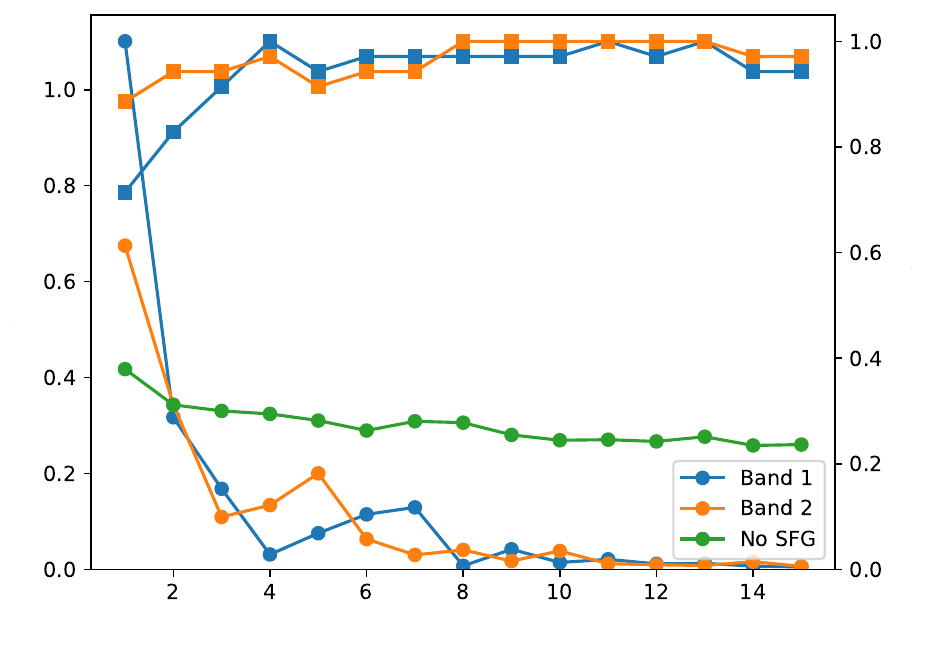}};

            \node[font=\footnotesize,align=center] at ([yshift=-25mm]main.center) {Epoch};
            \node[font=\footnotesize, rotate=90, align=center] (Loss) at ([xshift=1mm]main.west) {Loss};
            \node[circle,fill,inner sep=1.5pt] at ([yshift=1mm]Loss.east) {};
            \node[font=\footnotesize, rotate=-90, align=center] (Acc) at ([xshift=-1mm]main.east) {Accuracy};
            \node[rectangle,fill,inner sep=1.5pt] at ([yshift=-1mm]Acc.east) {};

            \node[
                anchor=north east,
                inner sep=1pt,
                fill=white,
                line width=0.4pt
            ] (inset) at ($(main.north east)+(-0.15\textwidth,-0.15\textwidth)$)
            {\includegraphics[width=0.5\linewidth]
                {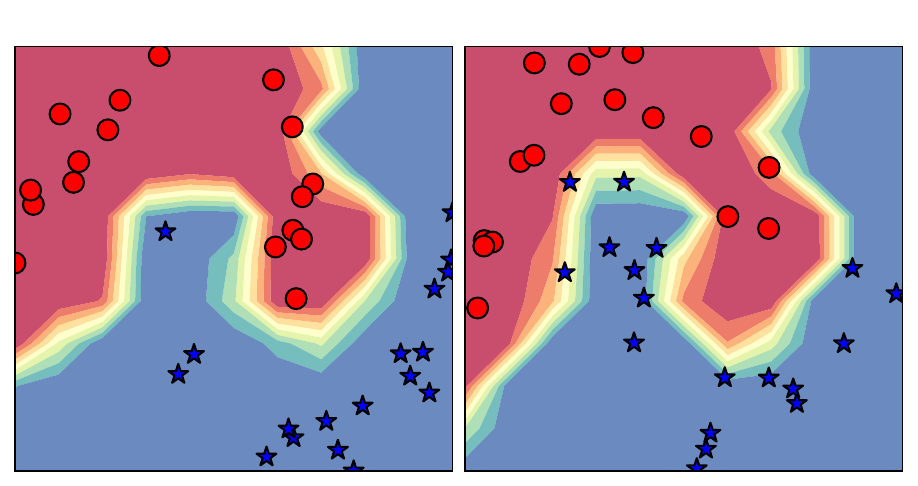}};
            \node[font=\tiny,align=center] at ([xshift=-9mm,yshift=0mm]inset.north) {Band 1};
            \node[font=\tiny,align=center] at ([xshift=9mm,yshift=0mm]inset.north) {Band 2};
            
            \node[above left =-7mm and -3mm of main] {(a)};
        \end{tikzpicture}
        \label{fig:batch}
    \end{subfigure}
    \begin{subfigure}{0.45\textwidth}
        \centering
        \begin{tikzpicture}
            \node[anchor=south west,inner sep=0] (main)
                {\includegraphics[width=\linewidth]
                {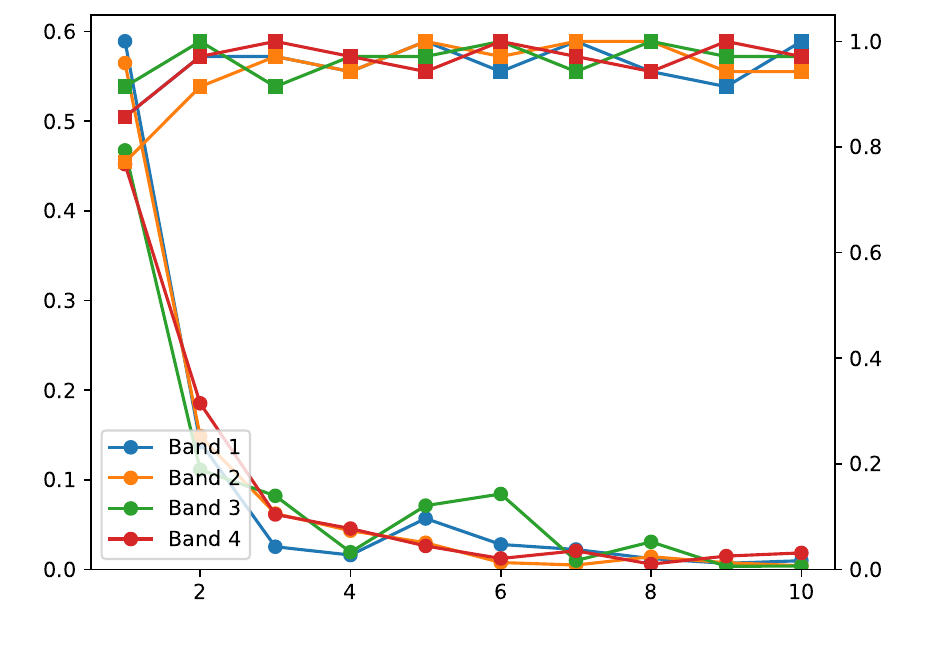}};

            \node[font=\footnotesize,align=center] at ([yshift=-25mm]main.center) {Epoch};
            \node[font=\footnotesize, rotate=90, align=center] (Loss) at ([xshift=1mm]main.west) {Loss};
            \node[circle,fill,inner sep=1.5pt] at ([yshift=1mm]Loss.east) {};
            \node[font=\footnotesize, rotate=-90, align=center] (Acc) at ([xshift=-1mm]main.east) {Accuracy};
            \node[rectangle,fill,inner sep=1.5pt] at ([yshift=-1mm]Acc.east) {};

            \node[
                anchor=north east,
                inner sep=1pt,
                fill=white,
                line width=0.4pt
            ] (inset) at ($(main.north east)+(-0.15\textwidth,-0.1\textwidth)$)
            {\includegraphics[width=0.4\linewidth]
                {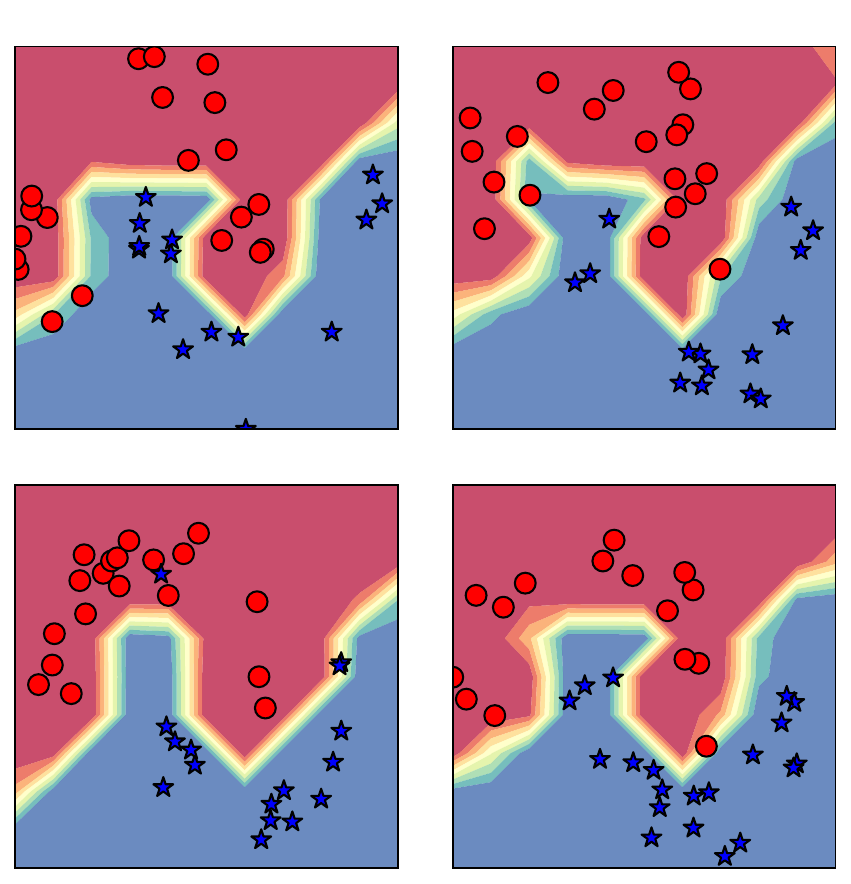}};

            \node[font=\tiny,align=center,rotate=90] at ([xshift=-1mm,yshift=7mm]inset.west) {Band 1};
            \node[font=\tiny,align=center,rotate=90] at ([xshift=-1mm,yshift=-7mm]inset.west) {Band 3};
            \node[font=\tiny,align=center,rotate=-90] at ([xshift=1mm,yshift=7mm]inset.east) {Band 2};
            \node[font=\tiny,align=center,rotate=-90] at ([xshift=1mm,yshift=-7mm]inset.east) {Band 4};
            \node[above left =-7mm and -3mm of main] {(b)};
        \end{tikzpicture}
        \label{fig:quad}
    \end{subfigure}
    \begin{subfigure}{0.45\textwidth}
        \centering
    
        \begin{tikzpicture}
            \node[anchor=south west,inner sep=0] (main)
                {\includegraphics[width=\linewidth]
                {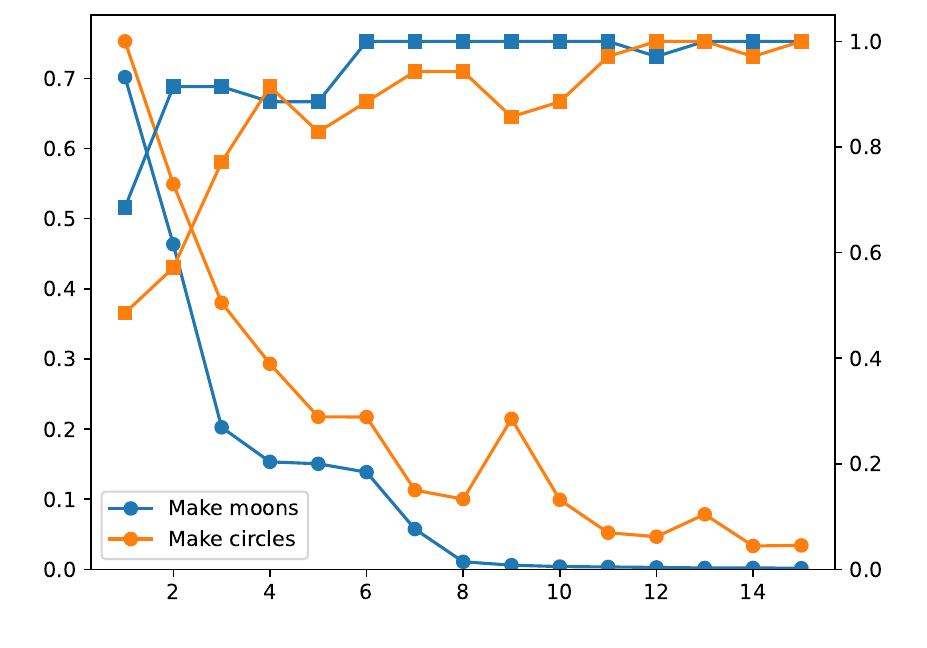}};

            \node[font=\footnotesize,align=center] at ([yshift=-25mm]main.center) {Epoch};
            \node[font=\footnotesize, rotate=90, align=center] (Loss) at ([xshift=1mm]main.west) {Loss};
            \node[circle,fill,inner sep=1.5pt] at ([yshift=1mm]Loss.east) {};
            \node[font=\footnotesize, rotate=-90, align=center] (Acc) at ([xshift=-1mm]main.east) {Accuracy};
            \node[rectangle,fill,inner sep=1.5pt] at ([yshift=-1mm]Acc.east) {};

            \node[
                anchor=north east,
                inner sep=1pt,
                fill=white,
                line width=0.4pt
            ] (inset) at ($(main.north east)+(-0.12\textwidth,-0.15\textwidth)$)
            {\includegraphics[width=0.5\linewidth]
                {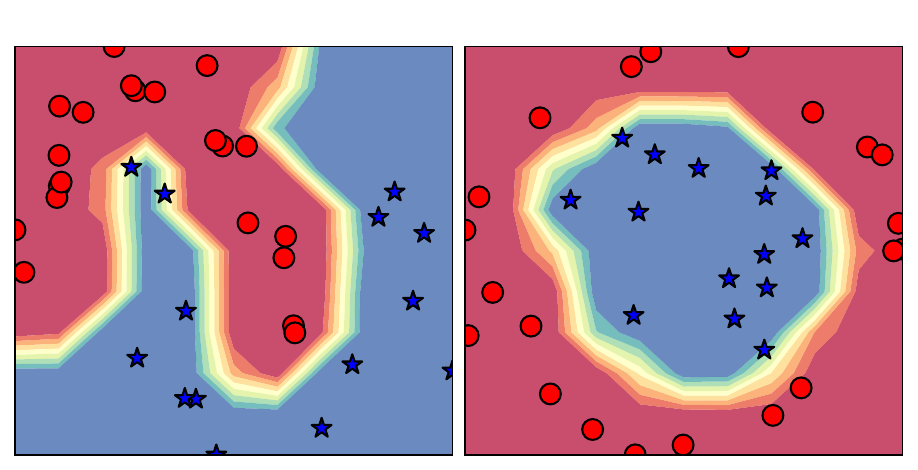}};
            \node[font=\tiny,align=center] at ([xshift=-9mm,yshift=0mm]inset.north) {Make-moons};
            \node[font=\tiny,align=center] at ([xshift=9mm,yshift=0mm]inset.north) {Make-circles};
            \node[above left =-7mm and -3mm of main] {(c)};
        \end{tikzpicture}
        \label{fig:multitask}
    \end{subfigure}
	\vspace{-3mm}
    
    \caption{Losses and accuracies versus epoch, and final decision boundary plots for each band in (a) two-band configuration, (b) four-band configuration, and (c) two-band, performing different tasks. Decision boundaries represent model output for each point in the 2D input space, interpolated between a grid of 11x11 trial points. Sets of testing points are shown, with ground-truth class indicated by color and shape. Also in (a) is the average loss performance of the architecture with the physical layer removed.}
    \label{fig:training}
\end{figure}

In both configurations, the models achieved high classification accuracy and loss convergence. For the two-band architecture, losses were reduced from 1.1 and 0.67 to 0.005 and 0.006 respectively. Accuracies were relatively stable at 97\% and 100\% respectively, but slightly reduced to 94\% and 97\% near the end of training. When the model was reloaded later after recoupling and recalibration, accuracies were measured at 98.6\% and 94\% on 70 test points each. In the four-band experiment, losses were reduced from ~0.5 to below 0.018 on all bands, with accuracies plateauing between 94\% and 100\%. Loss and accuracy vs. epoch curves for each configuration are shown in Fig. \ref{fig:training}(a,b). Additionally, we plot decision boundaries of each band in the 2D input space, representing the output of the trained model. Boundary plots are interpolated between a grid of 11x11 trial points. 15 epoch training runs took approximately 5 hours, due to waveshaper interfacing delays and OSA sweeps. Over this duration the fiber coupling, FPC polarization, and phase alignment gradually drift away from ideal, degrading performance. Both the delays and instabilities are symptoms of our experimental setup, and we expect would be negated in an on-chip optical system.

To demonstrate the training contribution of the upconversion, the two-band experiment was repeated with the SHG/SFG layer omitted. This silicon-only computation had only minimal nonlinearity from the LayerNorm layer. These results are also in Fig. \ref{fig:training}(a). Convergence was very slow and failed to fall under an average band loss of 0.2 during the 15 epoch training period. This indicates that the upconversion is a critical source of nonlinearity and trainability in the architecture. No other source of non-linearity was implemented on digital layers nor physically.

In addition, the system was tested in the two-band setup, with two different classifiers performing different tasks. The Scikit-learn make-moons and make-circles sets were used, with each model given 35 training points per epoch. As shown in Fig. \ref{fig:training}(c), the classifiers were able to successfully converge and train on different tasks, operating independently while still being performed in parallel in the same upconversion operation. This multitasking capability has potential utility, for instance in a mixture-of-experts system \cite{Liu:26}.

The four-band configuration experienced slightly worse plateau losses and accuracies. This is likely the result of reduced band size (and thus reduced layer size) and variability between the upconversion responses of the bands. Each band has slightly different non-idealities due to imperfect phase matching, coupling, intensity calibration, and phase calibration. The more bands in the system, the more deviations will perturb the model away from perfect convergence.

In principle this system could be extended to 8 concurrent bands or beyond. However, for a consistent layer size the number of required comb lines triples for every doubling of the operating bands. This quickly reaches the limits of our comb line generator and the phase matching properties of the PPLN waveguide. A waveguide engineered with a wider phase matching peak could push these limits \cite{mundhra2025optimizingnearsinglemodetype0}.

In this architecture, we utilize only the intraband interactions and discard interbands. Conceivably the interband of two layers could be measured and passed to the rest of the model to assist classification. Or, if interband spectra hold enough information to classify multiple points, perhaps the band spacing structure that preserves intraband isolation could be circumvented, and comb line utilization could be increased to unity. Much more promising however is the use of the interbands as traditional convolutions between an activation vector and a kernel, for use in a convolutional neural network (CNN) \cite{Dangi26}. Though this halves parallelization, optical CNNS are a promising avenue for photonic computation \cite{cottle2020opticalconvolutionalneuralnetworks, jimaging9110241, Yang:23}, and would be well suited for a parallelizable comb line upconversion system.

\section{Conclusion} 

In summary, we have demonstrated a parallelized NPNN that enables simultaneous machine-learning operations across multiple frequency channels. As a proof of concept, we demonstrate parallel forward passes across two and four isolated frequency bands with low optical loss, high classification accuracy, and minimal cross-interference. We further demonstrate the simultaneous execution of two distinct classification tasks, highlighting the ability of the NPNN to parallelize heterogeneous machine-learning workloads within the same photonic processor. To further improve the reliability and consistency of the NPNN, we introduce and experimentally demonstrate a comb-line phase-flattening technique that enables more uniform nonlinear interactions across frequency channels. Together, these results demonstrate that frequency-domain parallelization can increase the computational throughput of NPNNs without proportionally increasing hardware resources or processing time. Future work will focus on increasing the parallelization depth and extending the architecture to more complex models, including optical CNNs. The demonstrated compatibility with integrated nonlinear photonic platforms \cite{wang2018integrated, chen2021, Ryckeboer:13, geng:24, Willner:18, Wang2026} provides a pathway toward compact, high-throughput, and energy-efficient photonic processors for scalable parallel optical computing.


\appendix

\printcredits

\section*{Declaration of competing interest}
The authors declare that they have no known competing financial
interests or personal relationships that could have appeared to influence
the work reported in this paper.
\section*{Acknowledgements}
This research was supported in part by ACC-New Jersey under grant number W15QKN18D0040.
\section*{Data availability}
The data and result analysis presented in this study are publicly available in the GitHub repository \url{https://github.com/JackAttackCT/Parallel_NN_SHG.git}
\bibliographystyle{elsarticle-num}

\bibliography{references}



\end{document}